\documentclass[11pt,a4paper]{article}
\newif\ifPaperFromRepoRoot
\IfFileExists{paper.tex}{\PaperFromRepoRoottrue}{\PaperFromRepoRootfalse}
\makeatletter
\ifPaperFromRepoRoot
  \def\input@path{{hlc/}}
\else
  \def\input@path{{../}}
\fi
\makeatother
\PassOptionsToPackage{table}{xcolor}
\usepackage{hlc}
\usepackage{textcomp}
\usepackage{tikz}
\usetikzlibrary{arrows.meta}
\usepackage{algorithm}
\usepackage{algpseudocode}
\usepackage{wrapfig}
\usepackage{listings}
\usepackage{placeins}
\usepackage{flafter}
\usepackage{needspace}
\tcbuselibrary{skins}

\ifPaperFromRepoRoot
  \graphicspath{{figures/}}
\else
  \graphicspath{{../figures/}{../}}
\fi

\newcommand{\PaperWrappedScale}{0.90}
\newlength{\PaperWrappedOriginalWidth}
\newlength{\PaperWrappedWidth}
\newcommand{\PaperSetWrappedWidth}[1]{%
  \setlength{\PaperWrappedOriginalWidth}{#1}%
  \setlength{\PaperWrappedWidth}{\PaperWrappedScale\PaperWrappedOriginalWidth}%
}
\newsavebox{\PaperFindingPlotBox}
\newsavebox{\PaperFindingWrappedBox}
\newlength{\PaperFindingAvailable}
\NewDocumentEnvironment{paperfindingfigure}{m +b}{%
  \PaperSetWrappedWidth{#1}%
  \sbox{\PaperFindingPlotBox}{\begin{minipage}[t]{\PaperWrappedWidth}
  \setlength{\parskip}{0pt}%
  \centering
  \renewcommand{\caption}[1]{\gdef\PaperSavedFindingCaption{##1}}%
  \renewcommand{\label}[1]{\gdef\PaperSavedFindingLabel{##1}}%
  #2%
  \end{minipage}}%
  \sbox{\PaperFindingWrappedBox}{\begin{minipage}[t]{\PaperWrappedWidth}
  \setlength{\parskip}{0pt}%
  \usebox{\PaperFindingPlotBox}\par\vspace{-10pt}%
  \captionsetup{type=figure,position=bottom,skip=2pt}%
  \caption{\PaperSavedFindingCaption}%
  \label{\PaperSavedFindingLabel}%
  \end{minipage}}%
  \setlength{\PaperFindingAvailable}{\pagegoal}%
  \ifdim\PaperFindingAvailable=\maxdimen
    \setlength{\PaperFindingAvailable}{\textheight}%
  \fi
  \addtolength{\PaperFindingAvailable}{-\pagetotal}%
  \ifdim\PaperFindingAvailable>\dimexpr\ht\PaperFindingWrappedBox+\dp\PaperFindingWrappedBox+2\intextsep+\baselineskip\relax
    \wrapfigure{r}{\PaperWrappedWidth}%
    \usebox{\PaperFindingWrappedBox}%
    \endwrapfigure%
  \else
    \addtocounter{figure}{-1}%
    \begin{figure}[!htbp]
    \centering
    \usebox{\PaperFindingPlotBox}\par\vspace{-10pt}%
    \captionsetup{position=bottom,skip=2pt}%
    \caption{\PaperSavedFindingCaption}%
    \label{\PaperSavedFindingLabel}%
    \end{figure}%
  \fi
}{}
\newenvironment{paperfigure}[1]{%
  \PaperSetWrappedWidth{#1}%
  \wrapfigure{r}{\PaperWrappedWidth}%
}{\endwrapfigure}
\newsavebox{\PaperWrappedTableBox}
\NewDocumentEnvironment{papertable}{m +b}{%
  \PaperSetWrappedWidth{#1}%
  \sbox{\PaperWrappedTableBox}{\begin{minipage}[t]{\PaperWrappedOriginalWidth}
  \renewcommand{\caption}[1]{\gdef\PaperSavedTableCaption{##1}}%
  \renewcommand{\label}[1]{\gdef\PaperSavedTableLabel{##1}}%
  #2%
  \end{minipage}}%
  \wraptable{r}{\PaperWrappedWidth}%
  \centering
  \resizebox{\PaperWrappedWidth}{!}{\usebox{\PaperWrappedTableBox}}\par
  \captionsetup{skip=5pt}%
  \caption{\PaperSavedTableCaption}%
  \label{\PaperSavedTableLabel}%
  \endwraptable%
}{}

\newcommand{\PaperBenchmarkTableBody}[1]{%
  \begingroup
  \renewcommand{\small}{\fontsize{9.5}{10}\selectfont}%
  #1\endgroup
}
\newcommand{\PaperMechanismBegin}{\Needspace{6\baselineskip}}
\newcommand{\PaperMechanismEnd}{}
\newcommand{\PaperMechanismEarlyVisual}[1]{}
\newcommand{\PaperMechanismLateVisual}[1]{%
  \begin{figure}[!ht]#1\end{figure}%
}
\newcommand{\PaperMechanismFindingsBreak}{}
\newcommand{\PaperNeedspace}[1]{\Needspace{#1}}
\newcommand{\PaperResultsStart}{\Needspace{8\baselineskip}}
\newcommand{\PaperFindingNeedspace}{\Needspace{10\baselineskip}}
\newcommand{\PaperFindingFigureSpace}[1]{}
\newcommand{\PaperFindingEarlyVisual}[1]{#1}
\newcommand{\PaperFindingLateVisual}[1]{}
\newcommand{\PaperEffectivenessGraphicWidth}{\linewidth}
\newcommand{\PaperCostFigureEarly}[1]{}
\newcommand{\PaperCostFigureLate}[1]{#1}
\newcommand{\PaperTeaserFirstPage}[1]{}
\newcommand{\PaperTeaserInline}[1]{#1}
\newcommand{\PaperFrameworkEarly}[1]{#1}
\newcommand{\PaperFrameworkLate}[1]{}
\newcommand{\PaperEarlyFloat}[1]{}
\newcommand{\PaperPairedTableFont}{\fontsize{7.8}{9.3}\selectfont}
\newcommand{\PaperModeP}{P}\newcommand{\PaperModeL}{L}\newcommand{\PaperModeNote}{ P and L denote pointwise and listwise.}
\newcommand{\PaperGroupCIFont}{\fontsize{6.6}{7.6}\selectfont}

\newcommand{\PaperClearWrap}{\par\WFclear}
\newcommand{\PaperClearTableWrap}{%
  \par
  \ifnum\value{WF@wrappedlines}>1
    \vspace*{\dimexpr\value{WF@wrappedlines}\baselineskip\relax}%
  \fi
  \WFclear
}

\makeatletter
\newcommand{\PaperAppendixSetup}{%
  \setlength{\@fptop}{0pt}%
  \setlength{\@dblfptop}{0pt}%
  \setlength{\@fpsep}{12pt}%
  \setlength{\@dblfpsep}{12pt}%
  \RenewDocumentEnvironment{papertable}{m}{%
    \begin{table}[htbp]\centering
  }{%
    \end{table}%
  }%
}
\makeatother
\apptocmd{\thebibliography}{\interlinepenalty=10000\clubpenalty=10000\widowpenalty=10000}{}{}

\newcounter{finding}
\definecolor{Ink}{HTML}{111111}
\definecolor{Hair}{HTML}{D9D5CE}
\definecolor{Panel}{HTML}{F3F1ED}
\definecolor{BlueL}{HTML}{DDEBFA}\definecolor{BlueM}{HTML}{8DBBEA}\definecolor{BlueD}{HTML}{3B78BF}
\definecolor{PeachL}{HTML}{FFE7D8}\definecolor{PeachM}{HTML}{F7B48D}\definecolor{PeachD}{HTML}{D9824F}
\definecolor{PinkL}{HTML}{FDE3ED}\definecolor{PinkM}{HTML}{F3A7C4}\definecolor{PinkD}{HTML}{CF6C95}
\definecolor{LavenderL}{HTML}{EDE6FA}\definecolor{LavenderM}{HTML}{BDA8EA}\definecolor{LavenderD}{HTML}{7F64C6}
\definecolor{MintL}{HTML}{DDF4EA}\definecolor{MintM}{HTML}{92D8BC}\definecolor{MintD}{HTML}{3E9B77}
\definecolor{LemonL}{HTML}{FFF5CF}\definecolor{LemonM}{HTML}{F5D76E}\definecolor{LemonD}{HTML}{C29D23}
\definecolor{BelowInk}{HTML}{B8473A}   % reranking fell below the first-stage order
\colorlet{JevWash}{BlueL!62!white}      % rows of the typed decision model
\colorlet{PointwiseWash}{LemonL}        % best pointwise value in a column
\colorlet{ListwiseWash}{PinkL}          % best listwise value in a column
\colorlet{TableStripe}{Panel!42!white}
\colorlet{TableHeaderFill}{Panel}
\colorlet{FindingBlue}{BlueD}
\colorlet{FindingGreen}{MintD}
\colorlet{FindingGold}{LemonD}
\colorlet{FindingBlueSoft}{BlueL}
\colorlet{FindingGreenSoft}{MintL}
\colorlet{FindingGoldSoft}{LemonL}

\newcommand{\FindingHue}[1]{\ifcase#1 Panel\or Blue\or Mint\or Lemon\or Pink\else Panel\fi}
\DeclareRobustCommand{\FindingBadge}[1]{%
  \begingroup\edef\FindingBadgeHue{\FindingHue{#1}}%
  \tikz[baseline=(findingmarker.base)]{%
    \node[circle,fill=\FindingBadgeHue M,draw=\FindingBadgeHue D,line width=.45pt,
      inner sep=0pt,minimum size=1.16em,font=\sffamily\bfseries\scriptsize,text=Ink]
      (findingmarker) {#1};}%
  \endgroup}
\DeclareRobustCommand{\FindingRef}[2]{%
  \hyperref[#2]{\FindingBadge{#1}\nobreakspace\textbf{Finding~#1}}}
\newtcolorbox{findingbox}[1][]{%
  enhanced,frame hidden,boxrule=0pt,arc=3.5pt,
  colback=\FindingHue{\value{finding}}L!82!white,coltext=Ink,
  left=7.5pt,right=7.5pt,top=6pt,bottom=6.5pt,
  before skip=6pt,after skip=8pt,
  fontupper=\raggedright,
  before upper={\FindingBadge{\arabic{finding}}\hspace{.45em}},
  #1}

\newcommand{\TableHeader}{\rowcolor{TableHeaderFill}}
\let\TableHeaderBlue\TableHeader

\newcommand{\FamilyBreak}{\arrayrulecolor{Hair}\specialrule{.5pt}{0pt}{0pt}\arrayrulecolor{black}}
\newcommand{\JevRow}{\rowcolor{JevWash}}
\colorlet{NeuralWash}{Hair!60!white}
\newcommand{\AheadJev}{\cellcolor{BlueL}}
\newcommand{\AheadLLM}{\cellcolor{PeachL}}
\newcommand{\AheadNeural}{\cellcolor{NeuralWash}}
\newcommand{\AheadList}{\cellcolor{PinkL}}
\newcommand{\AheadPoint}{\cellcolor{LemonL}}
\newcommand{\Swatch}[2]{{\setlength{\fboxsep}{1.3pt}\colorbox{#1}{\vphantom{Ag}#2}}}

\newcommand{\CIFont}{\fontsize{7.1}{8}\selectfont}
\newcommand{\ResultCI}[3]{#1\,{\CIFont[#2,\,#3]}}
\newcommand{\ResultStack}[3]{\shortstack[c]{#1\\[-1pt]{\fontsize{7.6}{8.2}\selectfont[#2,\,#3]}}}

\makeatletter
\newcommand{\IfCellFlag}[3]{\in@{#1}{#2}\ifin@#3\fi}
\makeatother
\newcommand{\Cell}[3]{\if\relax\detokenize{#2}\relax\makebox[2.15em][r]{#1}\else\makebox[2.15em][r]{#1}\,{\CIFont\makebox[5.4em][l]{[#2,\,#3]}}\fi}
\newcommand{\BelowMark}{\llap{\textcolor{BelowInk}{\raisebox{.2ex}{$\scriptscriptstyle\blacktriangledown$}}\hspace{1.5pt}}}
\newcommand{\TCell}[5]{%
  \IfCellFlag{point}{#1}{\cellcolor{PointwiseWash}}%
  \IfCellFlag{list}{#1}{\cellcolor{ListwiseWash}}%
  \Cell{\IfCellFlag{below}{#1}{\BelowMark}\IfCellFlag{best}{#1}{\bfseries}#3}{#4}{#5}}

\newcommand{\JevName}[1]{\textbf{#1}}
\newcommand{\TableHead}[1]{\textbf{#1}}

\newcommand{\PanelRow}[3]{%
  \rowcolor{TableHeaderFill}\multicolumn{6}{l}{\rule{0pt}{13pt}\hspace{4pt}%
  \textbf{#1}\hspace{.6em}\textbf{#2}\hspace{.6em}{\footnotesize #3}} \\}
\newcommand{\GroupRow}[2]{%
  \multicolumn{6}{l}{\rule{0pt}{12.5pt}\hspace{4pt}\csname Role#1\endcsname\hspace{.45em}{\footnotesize\itshape #2}} \\}

\ExplSyntaxOn
\NewDocumentCommand{\Autoref}{m}
  {
    \str_if_eq:eeTF { \str_range:nnn {#1} {1} {4} } {app:}
      { \hyperref[#1]{Appendix\nobreakspace\ref*{#1}} }
      { \autoref{#1} }
  }
\ExplSyntaxOff
\AtBeginDocument{%
}

\tcbuselibrary{breakable}

\newcommand{\methodname}{JevRerank}
\DeclareRobustCommand{\method}{\textrm{\textsc{\methodname}}}

\title{\method{}: Typed Decision Models as\\Reranking Agents in Information Retrieval}
\hlcauthor[1]{Yifan Simon Liu}
\hlcauthor[2]{Qianfeng Wen}
\hlcauthor[3]{Zexi Jin}
\hlcauthor[4]{Xin Liu}
\hlcauthor[2]{Difan Jiao}
\hlcauthor[2]{Zhenwei Tang}
\hlcaffiliations{%
  \textsuperscript{1}Department of Mechanical \& Industrial Engineering\quad
  \textsuperscript{2}Department of Computer Science\\
  \textsuperscript{3}Ontario Institute for Studies in Education\quad
  \textsuperscript{4}Faculty of Information\\
  University of Toronto}
\hlccorrespondence{\href{mailto:yifanliu.liu@mail.utoronto.ca}{yifanliu.liu@mail.utoronto.ca}}
\hypersetup{pdftitle={\methodname: Typed Decision Models as Reranking Agents in Information Retrieval},pdfauthor={Yifan Simon Liu, Qianfeng Wen, Zexi Jin, Xin Liu, Difan Jiao, Zhenwei Tang}}
\begin{document}
% Shared manuscript body. Edit this file or its inputs for both editions.
\maketitle

\begin{abstract}
Typed decision models predict probability distributions over a specified answer set given an input state and a question. This makes them a natural fit for reranking in information retrieval, where these probabilities can provide relevance scores and candidate preferences. However, suitable ranking formulations and their effectiveness remain underexplored. In this paper, we introduce \method{} with three formulations: pointwise relevance scoring, pairwise document comparison, and listwise ranking through windowed candidate selection. Experiments with Jev 1.13 (Jev) in the pointwise and listwise formulations show that it improves upon both BM25 and BGE-base-en-v1.5 retrieval baselines and achieves competitive ranking quality at substantially lower standardized reranking API cost than proprietary LLMs. In particular, pointwise Jev shows a clear advantage over the evaluated proprietary pointwise LLMs on reasoning-intensive retrieval tasks. These findings establish Jev as a viable reranker, with its effectiveness depending on both the ranking formulation and the retrieval scenario.
\end{abstract}

\section{Introduction}
\label{sec:introduction}
\PaperTeaserFirstPage{% Figure 1, shared by both editions. Placement is chosen by the edition adapters:
% ACL floats it to the top of page 1's right column (\PaperTeaserFirstPage), HLC wraps it
% beside the second introduction paragraph (\PaperTeaserInline).
\begin{paperfigure}{0.56\textwidth}
\centering
\captionsetup{skip=5pt}
\includegraphics[width=\linewidth]{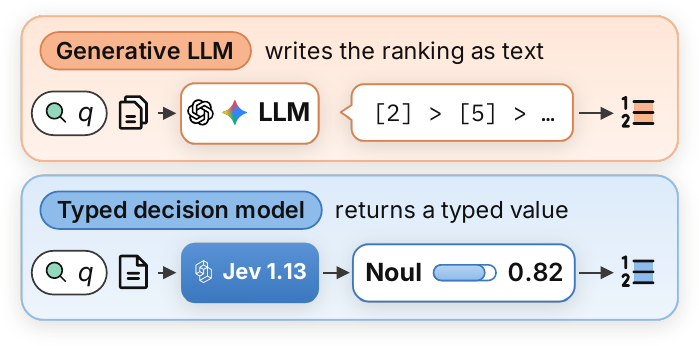}
\caption{\textbf{Generative and typed decision reranking.} A generative LLM produces a textual ranking. A typed decision model returns a value that the client uses to construct a ranking. The \texttt{Noul} value is illustrative.}
\label{fig:teaser}
\end{paperfigure}
}%
Reranking improves information retrieval by reordering the documents returned by a first-stage retriever. Common approaches include supervised neural rerankers trained on relevance data and general-purpose LLMs prompted to score or rank candidate documents \citep{nogueira2019,zhang2025,sun2023}.

\PaperTeaserInline{\PaperNeedspace{16\baselineskip}% Figure 1, shared by both editions. Placement is chosen by the edition adapters:
% ACL floats it to the top of page 1's right column (\PaperTeaserFirstPage), HLC wraps it
% beside the second introduction paragraph (\PaperTeaserInline).
\begin{paperfigure}{0.56\textwidth}
\centering
\captionsetup{skip=5pt}
\includegraphics[width=\linewidth]{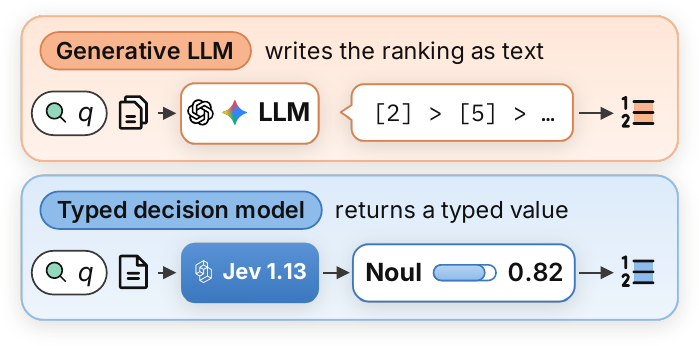}
\caption{\textbf{Generative and typed decision reranking.} A generative LLM produces a textual ranking. A typed decision model returns a value that the client uses to construct a ranking. The \texttt{Noul} value is illustrative.}
\label{fig:teaser}
\end{paperfigure}
}
\PaperFrameworkEarly{\begin{figure*}[!t]
\centering
\includegraphics[width=\textwidth]{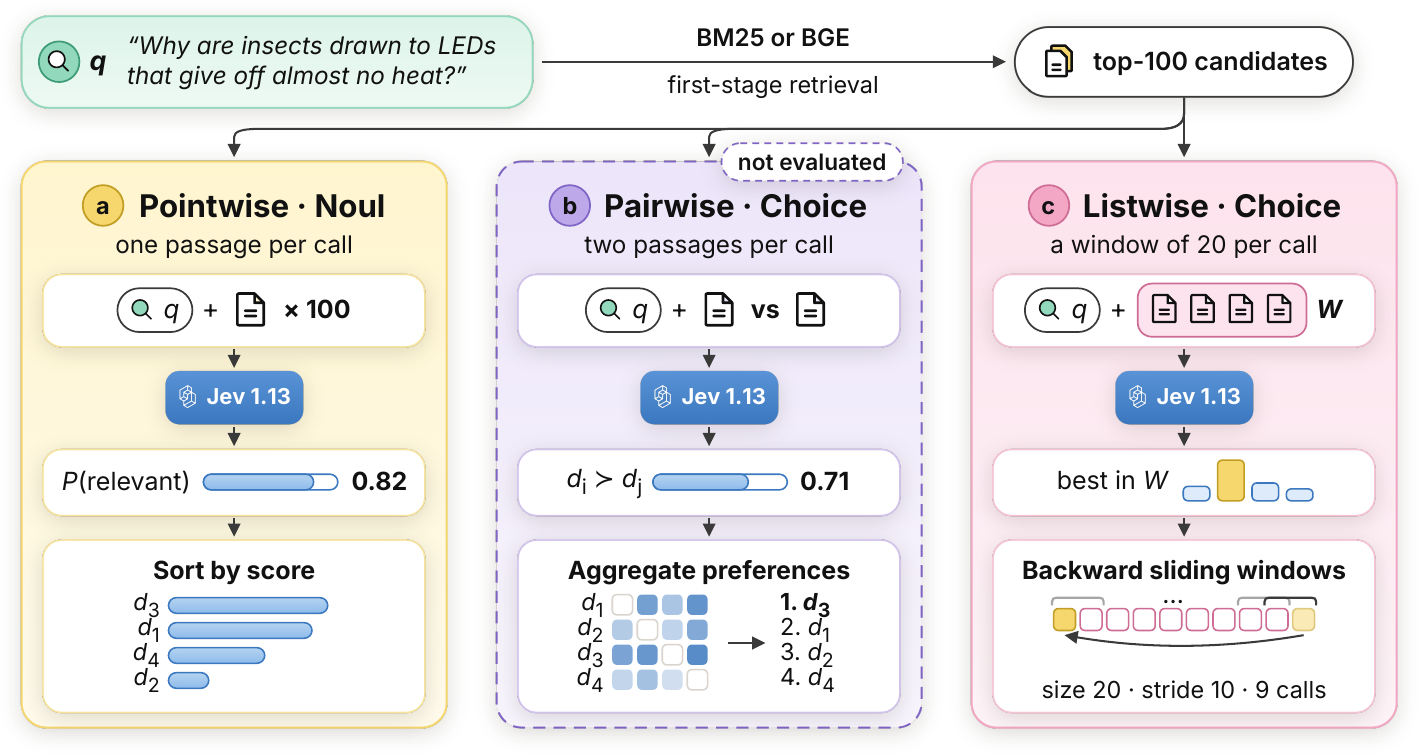}
\caption{\textbf{Typed decision reranking formulations.} Pointwise, pairwise, and listwise decisions use different input states and answer sets. Probabilities are illustrative.}
\label{fig:framework}
\end{figure*}

}

Typed decision models provide a general-purpose interface for making decisions from an input state. Given a state, a question, and a specified answer set, they predict a probability distribution over that set \citep{typesafe2026docs,cao2026,chen2026clef}. For example, Jev 1.13 (Jev) supports binary, categorical, and graded outputs through this interface. These outputs align naturally with reranking: probabilities over relevance labels can score individual documents, and probabilities over candidate choices can express relative preferences. The same interface therefore supports both independent relevance scoring and comparisons among documents (\Autoref{fig:teaser}).

However, the natural fit of typed decisions for reranking leaves important questions open. Jev's decision interface supports different ways of producing ranking signals, but how these decisions should be formulated into effective document rankings remains underexplored. It is also unclear how Jev-based rerankers compare with established methods in effectiveness and practical efficiency. We therefore evaluate ranking quality across retrieval tasks and compare standardized reranking API costs.

\PaperClearWrap
\PaperFrameworkLate{\begin{figure*}[!t]
\centering
\includegraphics[width=\textwidth]{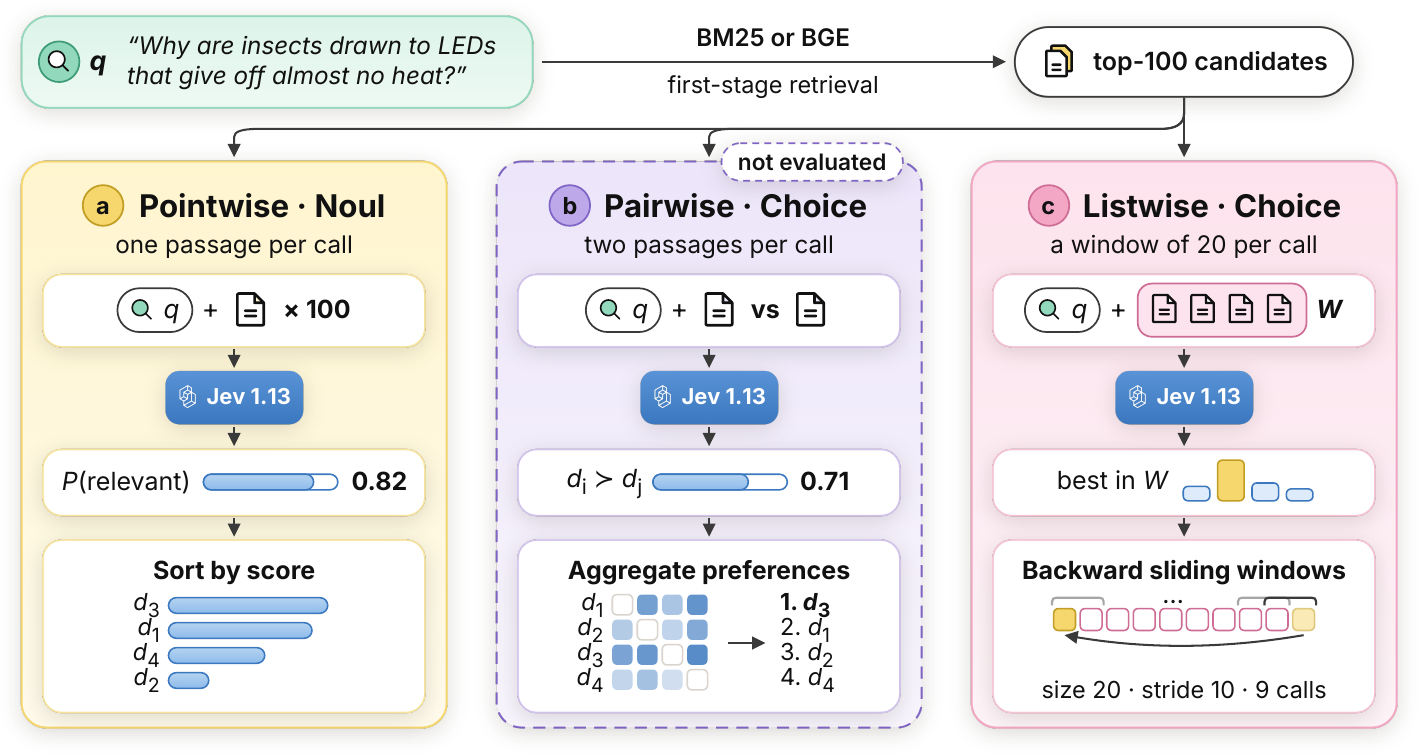}
\caption{\textbf{Typed decision reranking formulations.} Pointwise, pairwise, and listwise decisions use different input states and answer sets. Probabilities are illustrative.}
\label{fig:framework}
\end{figure*}

}

We introduce \method{}, a framework for using typed decision models as rerankers. As illustrated in \Autoref{fig:framework}, it organizes document ranking into three formulations. \emph{Pointwise} estimates the relevance of each document independently and sorts the resulting scores. \emph{Pairwise} compares two documents and combines their preferences into a ranking. \emph{Listwise} uses selection probabilities to order a window of candidates, then applies overlapping windows to the full candidate list. We evaluate the pointwise and listwise formulations.

We conduct extensive experiments on 23 datasets from TREC DL, BEIR, and BRIGHT, comparing \method{} with supervised rerankers and general-purpose LLMs using BM25 and BGE-base-en-v1.5 (BGE) candidate pools. Four findings emerge. \FindingRef{1}{finding:effectiveness} shows that both Jev formulations improve average quality over the initial BM25 and BGE retrieval orders. \FindingRef{2}{finding:price} demonstrates competitive quality at substantially lower standardized reranking API cost (\Autoref{fig:cost-quality}). \FindingRef{3}{finding:reasoning} highlights Jev's competitiveness on reasoning-intensive retrieval. \FindingRef{4}{finding:formulation} examines the effects of pointwise and listwise decisions, which differ between Jev and the evaluated proprietary LLMs. Overall, Jev is a feasible typed decision reranker, but its effectiveness depends on the ranking formulation and retrieval scenario.

Our contributions are as follows:
\begin{itemize}
    \item We introduce a framework for document reranking with typed decision models, defining pointwise, pairwise, and listwise formulations.
    \item We empirically compare \method{} with several families of rerankers across conventional, cross-domain, and reasoning-intensive retrieval benchmarks.
    \item We identify the strengths, formulation preferences, and total API cost tradeoffs of typed decision reranking, establishing Jev's viability and clarifying its dependence on the retrieval scenario.
\end{itemize}

\PaperNeedspace{6\baselineskip}
\section{Related Work}
\subsection{Neural Rerankers}
In information retrieval, reranking is the second stage of a retrieve-and-rerank pipeline. Given a query and a candidate set returned by a first-stage retriever, a reranker reorders the candidates to place the most relevant documents at the top. Supervised neural rerankers learn to score documents from relevance annotations \citep{lin2021survey}. monoBERT jointly encodes a query and a document with BERT to model their interactions \citep{nogueira2019}. monoT5 casts relevance assessment as text-to-text prediction and derives document scores from relevance-token probabilities \citep{nogueira2020}. RankT5 trains T5-based scoring models with pairwise or listwise ranking losses \citep{zhuang2022}. More recent work adapts larger pretrained language models to supervised relevance scoring. RankLLaMA fine-tunes a decoder-only model on query--document pairs \citep{ma2023}. Qwen3-Reranker supports instruction-aware relevance assessment and scores documents using the probabilities of relevance labels \citep{zhang2025}.

\subsection{LLM-Based Reranking}
General-purpose LLMs can also rerank documents through prompting. UPR scores a passage by the likelihood of generating the query conditioned on that passage \citep{sachan2022}. Pairwise Ranking Prompting asks the model to compare two passages and uses these preferences to construct a ranking \citep{qin2023}. Early listwise work prompts a model to directly order a set of candidate documents \citep{ma2023listwise}. RankGPT combines locally generated rankings through a sliding-window procedure \citep{sun2023}. RankZephyr adapts an open language model for listwise reranking using ranking supervision from stronger models \citep{pradeep2023}. Other approaches focus on reducing the work needed to obtain a ranking. Setwise prompting selects the most relevant document from a small group at each comparison step \citep{zhuang2024setwise}. FIRST derives a candidate ordering from the output logits at the first identifier position \citep{reddy2024}.

\PaperNeedspace{20\baselineskip}
\subsection{Typed Decision Models and Search}
% JevRank related-work comparison adapted to the HLC single-column page.
% Requires booktabs, tabularx, array, amssymb, natbib and xcolor[table].
% The palette is defined in finding-style.tex.
\begin{papertable}{0.54\textwidth}
\centering
\captionsetup{skip=5pt}
\begingroup
\fontsize{9.2}{11.2}\selectfont
\setlength{\tabcolsep}{1.5pt}
\setlength{\extrarowheight}{1.2pt}
\renewcommand{\arraystretch}{1.14}
\rowcolors{2}{TableStripe}{white}
\begin{tabularx}{\linewidth}{@{}>{\raggedright\arraybackslash}X>{\centering\arraybackslash}m{1.08cm}>{\centering\arraybackslash}m{2.18cm}>{\centering\arraybackslash}m{1.37cm}@{}}
\toprule
\TableHeader
\textbf{Study} & \textbf{Rerank} & \shortstack{\textbf{\# Typed}\\\textbf{configurations}} & \shortstack{\textbf{Dataset}\\\textbf{coverage}}\\
\midrule
SearchJev \citep{cao2026} & $\times$ & --- & ---\\
\citet{dinzinger2026rerankers} & $\checkmark$ & 2 & 10\\
\citet{li2026systemseval} & $\checkmark$ & 1 & 34\\

\textbf{\method{}} & $\checkmark$ & \textbf{5} & \textbf{23}\\
\bottomrule
\end{tabularx}
\endgroup
\caption{\textbf{Comparison with related work.} \method{} formalizes five ranking configurations for typed decision models and evaluates reranking across diverse retrieval domains.}
\label{tab:related-comparison}
\end{papertable}

Typed decision models predict probability distributions over a specified answer set given an input state and a question. Jev adopts this paradigm and uses Reinforcement Learning for Calibrated Decisions (RLCD) to optimize probabilistic decision-making \citep{typesafe2026docs}. Open implementations such as Kev, Laya, and Clef provide related decision interfaces for local deployment and adaptation \citep{palmer2026kev,convai2026laya,chen2026clef}.

Prior work has begun to explore typed decision models in search and retrieval. SearchJev investigates lightweight decision modules for relevance judgment, evidence assessment, and action selection within search agents \citep{cao2026}. More closely related to our work, \citet{dinzinger2026rerankers} and \citet{li2026systemseval} investigate typed decision models as rerankers for retrieval and RAG. \method{} extends these studies with a systematic study of ranking formulations for typed decision models and broader empirical coverage across diverse retrieval domains (\Autoref{tab:related-comparison}).

\PaperClearWrap
\FloatBarrier

\section{Methodology}
\label{sec:method}
A typed decision model takes an input state $x$, a question $Q$, and a specified answer set $\mathcal A$, and returns a probability distribution
\begin{equation}
p_\theta(a\mid x,Q,\mathcal A),\qquad a\in\mathcal A.
\label{eq:decision-interface}
\end{equation}
For reranking, the state contains a query $q$ and one or more retrieved documents. Given candidates $\mathcal D=\{d_1,\ldots,d_n\}$, \method{} converts these decisions into an ordering of the documents by relevance. \Autoref{fig:framework} illustrates three formulations that differ in their input states, questions, and answer sets. Subsequent expressions leave $Q$ implicit and retain $\mathcal A$ to distinguish relevance labels, grades, and candidate identifiers.

\subsection{Pointwise Reranking}
Pointwise reranking assesses each document independently with the state $x_i=(q,d_i)$. A \texttt{Noul} question uses the binary answer set $\mathcal A_{\mathrm N}=\{0,1\}$, where $1$ denotes relevance, and returns
\begin{equation}
s_i^{\mathrm{Noul}}=p_\theta(1\mid x_i,\mathcal A_{\mathrm N}).
\label{eq:pointwise}
\end{equation}
This score expresses how likely the document is to satisfy the relevance criterion.

A \texttt{Score} question uses $\mathcal A_{\mathrm S}=\mathcal G$, an ordered set of relevance grades. The document score is the expected relevance value:
\begin{equation}
s_i^{\mathrm{Score}}=\sum_{g\in\mathcal A_{\mathrm S}}u(g)\,p_\theta(g\mid x_i,\mathcal A_{\mathrm S}),
\label{eq:graded}
\end{equation}
where $u(g)$ assigns a numerical value to each grade. The grading scale captures different degrees of relevance, and the expectation summarizes them in a single score. Each variant keeps its answer set fixed across documents and ranks them in descending order of their scores.

\subsection{Pairwise Reranking}
Pairwise reranking compares two documents at a time \citep{qin2023}. The state is $x_{ij}=(q,d_i,d_j)$, and a \texttt{Choice} question asks which document is more relevant. Its answer set $\mathcal A_{ij}=\{i,j\}$ consists of the two candidate identifiers. The preference for $d_i$ is
\begin{equation}
p_{ij}=p_\theta(i\mid x_{ij},\mathcal A_{ij}).
\label{eq:pairwise}
\end{equation}
These preferences can support comparison-based sorting or an aggregate ranking score. For example, for $n>1$, the average preference for document $d_i$ is
\begin{equation}
s_i^{\mathrm{pair}}=\frac{1}{n-1}\sum_{j\ne i}p_{ij}.
\label{eq:pairwise-score}
\end{equation}
A higher aggregate score indicates stronger average preference for the document across its comparisons. Sorting these scores yields a document ranking.

\subsection{Listwise Reranking}
\label{sec:choice}
Listwise reranking presents a group of candidates $\mathcal W\subseteq\mathcal D$ in the shared state $x_{\mathcal W}=(q,\mathcal W)$. A \texttt{Choice} question asks which candidate is most relevant and uses the answer set $\mathcal A_{\mathcal W}=\{i\mid d_i\in\mathcal W\}$. For each $i\in\mathcal A_{\mathcal W}$, the selection probability provides a local ranking score:
\begin{equation}
s_i^{\mathrm{Choice}}(\mathcal W)=p_\theta(i\mid x_{\mathcal W},\mathcal A_{\mathcal W}).
\label{eq:listwise-choice}
\end{equation}
These probabilities express relative preference within the visible candidate group and form one distribution over $\mathcal A_{\mathcal W}$.

A \texttt{Score} question for each document uses the grade answer set $\mathcal A_{\mathrm S}=\mathcal G$ and conditions on the shared candidate context:
\begin{equation}
s_i^{\mathrm{Score}}(\mathcal W)=\sum_{g\in\mathcal A_{\mathrm S}}u(g)\,p_\theta(g\mid x_{\mathcal W},i,\mathcal A_{\mathrm S}).
\label{eq:listwise-score}
\end{equation}
Here, $i$ identifies the document assessed by the question. Each document receives its own grade distribution over $\mathcal A_{\mathrm S}$, with the candidate group available as context for the assessment.

Both variants sort their scores within $\mathcal W$ to obtain a local ranking. For larger candidate lists, local rankings can be combined through backward sliding windows \citep{sun2023}. Each window updates the current candidate order through its local permutation.

\section{Experiments}
\label{sec:setup}
\subsection{Benchmarks}
\label{sec:benchmarks}
We evaluate on 23 datasets from three benchmark families.

\noindent\textbf{TREC DL.}
The TREC Deep Learning passage-ranking benchmarks, DL19 and DL20, assess relevance for general search queries over a shared corpus of nearly nine million passages \citep{craswell2020,craswell2021}.

\noindent\textbf{BEIR.}
We use nine BEIR datasets for cross-domain retrieval across scientific, biomedical, financial, and other domains, with collections ranging from a few thousand to several million documents \citep{thakur2021}.

\noindent\textbf{BRIGHT.}
BRIGHT comprises twelve reasoning-intensive retrieval tasks across science, mathematics, programming, and other domains, with thousands to hundreds of thousands of documents per task \citep{su2024}.

Detailed dataset statistics appear in \Autoref{app:datasets}.

\subsection{Retrievers and Rerankers}
\label{sec:models}
\noindent\textbf{Retrievers.}
We construct lexical and dense candidate pools with BM25 \citep{robertson2009bm25} and BGE-base-en-v1.5 (BGE) \citep{xiao2023}, respectively. Each configuration reranks the retrieved top-100 head. Retrieval settings appear in \Autoref{app:retrieval}. We group rerankers into four categories.

\noindent\textbf{Neural rerankers.}
We include BGE-reranker-v2-m3 \citep{baai2024reranker}, Qwen3-Reranker-0.6B, and Qwen3-Reranker-4B \citep{zhang2025} for pointwise relevance scoring. RankZephyr 7B provides a listwise baseline with task-specific ranking training \citep{pradeep2023}.

\noindent\textbf{General-purpose proprietary LLMs.}
We evaluate GPT-5.6 Luna, GPT-5.6 Terra, Gemini 3.5 Flash, and Gemini 3 Pro with both pointwise scoring and listwise ranking.

\noindent\textbf{General-purpose open-source LLMs.}
We evaluate Qwen3-8B and Qwen3.5-27B with both pointwise scoring and listwise ranking.

\noindent\textbf{Typed decision models.}
We evaluate Jev 1.13 (Jev) with pointwise \texttt{Noul} and listwise \texttt{Choice}, without task-specific fine-tuning.

Listwise configurations use 20-document windows, a stride of 10, and one backward pass \citep{sun2023}. Model-specific settings and prompts appear in \Autoref{app:methods}.

\subsection{Evaluation}
\label{sec:evaluation}
We report nDCG@10 with linear relevance gains on a 0--100 scale. Every original query contributes to the mean within each dataset, followed by equal averaging across datasets. The All column averages the 23 datasets. The 95\% bootstrap intervals are detailed in \Autoref{app:significance}.

\PaperResultsStart
\begin{table*}[p]
\centering
\PaperBenchmarkTableBody{% Generated by scripts/build_overall_table.py from the evaluation export; do not edit by hand.
\begingroup
\small
\setlength{\tabcolsep}{4pt}
\renewcommand{\arraystretch}{1.1}
\rowcolors{0}{}{}
\begin{tabularx}{\textwidth}{l l *{4}{>{\centering\arraybackslash}X}}
\toprule
\TableHead{Model} & \TableHead{Mode} & \TableHead{TREC DL} & \TableHead{BEIR} & \TableHead{BRIGHT} & \TableHead{All} \\
\midrule
\PanelRow{A}{BM25 candidate pool}{top-100 reranked}
BM25 & Initial & \TCell{}{0}{49.24}{44.00}{54.24} & \TCell{}{0}{36.74}{26.17}{48.19} & \TCell{}{0}{13.69}{9.49}{18.01} & \TCell{}{0}{25.80}{18.81}{33.37} \\
\GroupRow{Neural}{Neural rerankers}
BGE-reranker-v2-m3 & Pointwise & \TCell{}{86}{71.00}{66.26}{75.49} & \TCell{}{54}{45.16}{33.56}{57.55} & \TCell{below}{0}{11.78}{8.53}{15.57} & \TCell{}{31}{29.99}{20.79}{40.25} \\
Qwen3-Reranker-0.6B & Pointwise & \TCell{}{71}{67.17}{62.30}{71.85} & \TCell{}{75}{48.46}{35.26}{63.39} & \TCell{}{33}{16.98}{13.54}{20.90} & \TCell{}{57}{33.66}{24.62}{43.49} \\
Qwen3-Reranker-4B & Pointwise & \TCell{}{90}{72.03}{67.51}{76.39} & \TCell{best,point}{100}{52.27}{39.16}{66.37} & \TCell{}{57}{20.84}{15.97}{25.88} & \TCell{}{86}{37.59}{28.45}{47.36} \\
RankZephyr 7B & Listwise & \TCell{}{89}{71.63}{66.68}{76.23} & \TCell{}{46}{43.83}{30.98}{58.33} & \TCell{}{26}{15.91}{12.47}{19.33} & \TCell{}{43}{31.68}{23.09}{41.46} \\
\GroupRow{Proprietary}{General-purpose proprietary LLMs}
GPT-5.6 Luna & Pointwise & \TCell{}{80}{69.56}{64.57}{74.30} & \TCell{}{68}{47.24}{34.40}{61.17} & \TCell{}{73}{23.38}{17.99}{29.20} & \TCell{}{80}{36.73}{28.38}{45.66} \\
 & Listwise & \TCell{}{93}{72.74}{67.88}{77.36} & \TCell{}{53}{44.91}{32.11}{59.72} & \TCell{}{93}{26.45}{20.34}{32.99} & \TCell{}{87}{37.70}{29.68}{46.63} \\
GPT-5.6 Terra & Pointwise & \TCell{}{80}{69.46}{64.42}{74.31} & \TCell{}{77}{48.66}{36.08}{62.61} & \TCell{}{86}{25.36}{19.87}{31.08} & \TCell{}{91}{38.31}{30.06}{47.23} \\
 & Listwise & \TCell{}{92}{72.50}{67.54}{77.15} & \TCell{}{66}{47.03}{34.43}{61.25} & \TCell{best,list}{100}{27.58}{21.31}{34.10} & \TCell{}{97}{39.10}{31.08}{47.91} \\
Gemini 3.5 Flash & Pointwise & \TCell{point}{90}{72.06}{67.50}{76.45} & \TCell{}{73}{48.08}{34.92}{62.38} & \TCell{}{86}{25.33}{19.32}{31.31} & \TCell{}{91}{38.30}{29.88}{47.22} \\
 & Listwise & \TCell{best,list}{100}{74.53}{69.76}{78.90} & \TCell{list}{75}{48.38}{35.68}{62.28} & \TCell{}{97}{27.03}{20.84}{33.45} & \TCell{best,list}{100}{39.51}{31.09}{48.51} \\
Gemini 3 Pro & Pointwise & \TCell{}{65}{65.64}{60.87}{70.26} & \TCell{}{55}{45.28}{32.87}{58.61} & \TCell{}{81}{24.63}{18.51}{30.95} & \TCell{}{76}{36.28}{28.33}{44.73} \\
 & Listwise & \TCell{}{90}{72.02}{67.02}{76.61} & \TCell{}{59}{45.87}{33.07}{60.30} & \TCell{}{91}{26.13}{19.85}{32.73} & \TCell{}{88}{37.85}{29.68}{46.53} \\
\GroupRow{Open}{General-purpose open-source LLMs}
Qwen3-8B & Pointwise & \TCell{}{56}{63.35}{58.37}{68.18} & \TCell{}{4}{37.39}{24.90}{51.98} & \TCell{}{56}{20.61}{15.85}{25.50} & \TCell{}{37}{30.89}{23.46}{39.44} \\
 & Listwise & \TCell{}{82}{70.04}{65.40}{74.34} & \TCell{}{25}{40.68}{28.38}{54.65} & \TCell{}{46}{19.09}{14.21}{23.89} & \TCell{}{45}{31.97}{23.78}{40.93} \\
Qwen3.5-27B & Pointwise & \TCell{}{74}{67.95}{62.96}{72.77} & \TCell{}{32}{41.65}{28.14}{57.29} & \TCell{}{75}{23.63}{17.68}{29.35} & \TCell{}{64}{34.54}{26.40}{43.50} \\
 & Listwise & \TCell{}{91}{72.36}{67.40}{76.89} & \TCell{}{50}{44.55}{31.08}{59.46} & \TCell{}{90}{25.92}{19.93}{31.67} & \TCell{}{83}{37.25}{29.14}{46.14} \\
\GroupRow{Typed}{Typed decision models (\method{})}
\JevRow
\JevName{Jev 1.13} & Pointwise & \TCell{}{88}{71.48}{66.55}{76.07} & \TCell{}{70}{47.60}{34.35}{61.89} & \TCell{point}{96}{27.01}{20.91}{33.46} & \TCell{point}{96}{38.93}{30.92}{47.54} \\
\JevRow
 & Listwise & \TCell{}{64}{65.47}{61.23}{69.62} & \TCell{}{51}{44.58}{32.85}{58.37} & \TCell{}{90}{26.00}{20.60}{31.36} & \TCell{}{80}{36.70}{29.30}{44.81} \\
\addlinespace[5pt]
\PanelRow{B}{BGE candidate pool}{top-100 reranked}
BGE-base-en-v1.5 & Initial & \TCell{}{0}{71.27}{66.80}{75.48} & \TCell{}{0}{45.93}{33.70}{59.32} & \TCell{}{0}{13.95}{10.90}{17.24} & \TCell{}{0}{31.45}{22.41}{41.39} \\
\GroupRow{Neural}{Neural rerankers}
BGE-reranker-v2-m3 & Pointwise & \TCell{}{80}{75.28}{70.73}{79.57} & \TCell{below}{34}{45.34}{34.03}{58.27} & \TCell{below}{0}{10.68}{7.87}{13.95} & \TCell{below}{0}{29.86}{20.11}{40.36} \\
Qwen3-Reranker-0.6B & Pointwise & \TCell{below}{0}{69.56}{64.86}{74.08} & \TCell{}{68}{50.88}{37.64}{65.27} & \TCell{}{27}{16.08}{12.57}{19.50} & \TCell{}{37}{34.35}{24.87}{44.50} \\
Qwen3-Reranker-4B & Pointwise & \TCell{}{90}{75.96}{71.78}{79.92} & \TCell{best,point}{100}{56.03}{43.49}{69.45} & \TCell{}{55}{21.94}{18.12}{25.51} & \TCell{}{84}{39.98}{30.61}{50.19} \\
RankZephyr 7B & Listwise & \TCell{}{95}{76.35}{72.14}{80.30} & \TCell{}{42}{46.70}{33.65}{60.77} & \TCell{}{28}{16.38}{12.89}{19.75} & \TCell{}{30}{33.46}{24.09}{43.81} \\
\GroupRow{Proprietary}{General-purpose proprietary LLMs}
GPT-5.6 Luna & Pointwise & \TCell{}{70}{74.54}{70.07}{78.78} & \TCell{}{55}{48.78}{35.56}{62.89} & \TCell{}{65}{23.84}{19.18}{28.07} & \TCell{}{68}{38.01}{29.55}{47.35} \\
 & Listwise & \TCell{}{79}{75.23}{70.46}{79.64} & \TCell{}{41}{46.47}{32.93}{61.61} & \TCell{}{91}{29.07}{23.62}{34.02} & \TCell{}{83}{39.89}{31.96}{48.61} \\
GPT-5.6 Terra & Pointwise & \TCell{}{79}{75.17}{70.66}{79.44} & \TCell{}{69}{50.95}{37.64}{64.73} & \TCell{}{71}{25.10}{21.27}{28.45} & \TCell{}{81}{39.57}{31.10}{48.76} \\
 & Listwise & \TCell{}{89}{75.92}{71.30}{80.23} & \TCell{}{56}{48.92}{35.92}{64.01} & \TCell{best,list}{100}{30.99}{25.55}{35.84} & \TCell{best,list}{100}{41.91}{34.03}{50.49} \\
Gemini 3.5 Flash & Pointwise & \TCell{best,point}{100}{76.69}{72.30}{80.83} & \TCell{}{74}{51.78}{37.85}{66.01} & \TCell{}{73}{25.58}{21.11}{29.41} & \TCell{}{86}{40.28}{31.51}{49.76} \\
 & Listwise & \TCell{list}{98}{76.51}{71.69}{81.01} & \TCell{list}{66}{50.57}{37.19}{65.10} & \TCell{}{85}{27.95}{22.21}{33.48} & \TCell{}{93}{41.02}{32.60}{49.90} \\
Gemini 3 Pro & Pointwise & \TCell{}{80}{75.29}{70.98}{79.38} & \TCell{}{58}{49.27}{35.78}{63.41} & \TCell{}{70}{24.89}{20.11}{28.94} & \TCell{}{74}{38.81}{30.36}{47.87} \\
 & Listwise & \TCell{}{88}{75.81}{71.22}{80.15} & \TCell{}{53}{48.45}{35.55}{62.94} & \TCell{}{92}{29.35}{24.06}{34.25} & \TCell{}{91}{40.87}{32.86}{49.55} \\
\GroupRow{Open}{General-purpose open-source LLMs}
Qwen3-8B & Pointwise & \TCell{}{51}{73.23}{68.79}{77.52} & \TCell{below}{0}{39.85}{26.61}{54.84} & \TCell{}{54}{21.71}{17.13}{25.53} & \TCell{}{28}{33.29}{25.38}{41.97} \\
 & Listwise & \TCell{}{74}{74.85}{70.43}{78.95} & \TCell{below}{27}{44.22}{31.18}{58.86} & \TCell{}{53}{21.52}{17.31}{25.40} & \TCell{}{43}{35.04}{26.80}{44.56} \\
Qwen3.5-27B & Pointwise & \TCell{}{29}{71.63}{66.91}{76.18} & \TCell{below}{28}{44.39}{30.64}{59.39} & \TCell{}{75}{25.89}{20.72}{30.30} & \TCell{}{60}{37.10}{28.91}{45.82} \\
 & Listwise & \TCell{}{78}{75.14}{70.32}{79.58} & \TCell{}{44}{47.02}{33.61}{62.13} & \TCell{}{88}{28.46}{23.47}{33.04} & \TCell{}{82}{39.78}{31.92}{48.40} \\
\GroupRow{Typed}{Typed decision models (\method{})}
\JevRow
\JevName{Jev 1.13} & Pointwise & \TCell{}{63}{74.03}{69.20}{78.62} & \TCell{}{63}{50.08}{36.33}{65.21} & \TCell{point}{91}{29.25}{23.82}{33.92} & \TCell{point}{95}{41.30}{33.00}{50.18} \\
\JevRow
 & Listwise & \TCell{}{36}{72.16}{67.94}{76.06} & \TCell{}{49}{47.82}{34.91}{62.28} & \TCell{}{90}{29.02}{24.72}{32.81} & \TCell{}{85}{40.13}{32.66}{48.35} \\
\bottomrule
\end{tabularx}
\endgroup
}
\caption{\textbf{Overall reranking results.} Dataset-macro nDCG@10 ($\times100$) over all original queries. All averages the 23 datasets. Brackets show 95\% bootstrap intervals, with query resampling within each TREC DL dataset and dataset resampling for the other columns. Within each panel and benchmark, \Swatch{PointwiseWash}{lemon} and \Swatch{ListwiseWash}{pink} mark the best pointwise and the best listwise value (the formulation colors of \Autoref{fig:framework}), bold marks the best value overall, and \textcolor{BelowInk}{$\scriptscriptstyle\blacktriangledown$} marks a value below the first-stage order. Further baseline results appear in \Autoref{app:repository}.}
\label{tab:overall}
\end{table*}

\section{Results and Discussion}
\label{sec:results}
\Autoref{tab:overall} summarizes ranking quality across candidate pools and benchmark families. We organize the results around four findings: overall reranking effectiveness, standardized reranking cost, reasoning-intensive retrieval, and ranking formulation.

\PaperFindingNeedspace
\subsection{Finding 1: Jev Is an Effective Reranker}
\refstepcounter{finding}\label{finding:effectiveness}
\begin{findingbox}
\textbf{Jev consistently improves over the initial retrieval order.}
Both pointwise and listwise Jev reranking raise average quality on BM25 and BGE candidates.
These gains across two retrieval strategies show that typed decision models provide useful relevance signals for reranking diverse candidate sets.
\end{findingbox}

\begin{paperfindingfigure}{0.42\textwidth}
\centering
\captionsetup{position=bottom,skip=2pt}
\includegraphics[width=\PaperEffectivenessGraphicWidth,trim=0 4bp 0 0,clip]{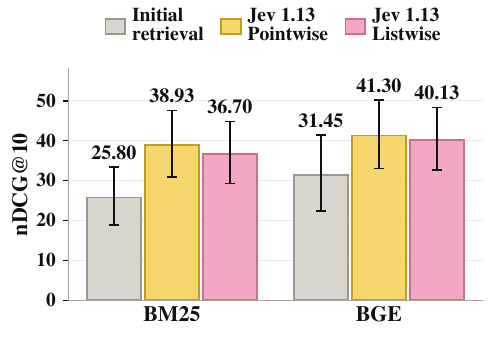}
\caption{\textbf{Overall reranking effectiveness.} Dataset-macro nDCG@10 across 23 datasets. Error bars show 95\% dataset-bootstrap intervals.}
\label{fig:effectiveness}
\end{paperfindingfigure}

Across all 23 datasets, Jev substantially improves the initial ranking quality under both candidate pools. With BM25 candidates, the average nDCG@10 rises from 25.80 for the first-stage retriever to 38.93 with pointwise Jev and 36.70 with listwise Jev. With BGE candidates, the corresponding values are 31.45, 41.30, and 40.13. \Autoref{fig:effectiveness} visualizes these full-query means together with descriptive 95\% dataset-bootstrap intervals. Pointwise Jev is stronger than listwise Jev on the overall average in both pools, but both formulations provide clear gains over the initial retrieval order. These results establish that typed decision models can serve as effective rerankers for both lexical and dense candidate sets.

\PaperClearWrap

\PaperFindingNeedspace
\subsection{Finding 2: Cost-Effective Reranking}
\label{sec:cost}
\refstepcounter{finding}\label{finding:price}
\begin{findingbox}
\textbf{Jev achieves competitive ranking quality at substantially lower standardized reranking API cost.}
\end{findingbox}

\newcommand{\PaperCostFigure}{%
\begin{paperfindingfigure}{0.60\textwidth}
\centering
\captionsetup{skip=5pt}
\includegraphics[width=\linewidth]{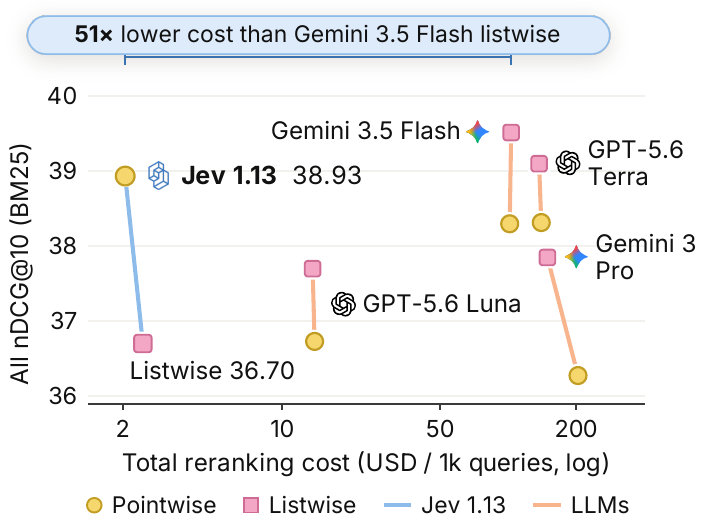}
\caption{\textbf{Ranking quality versus reranking cost.} Dataset-macro nDCG@10 and standardized single-pass API cost per 1,000 queries on BM25 candidates. Circles denote pointwise ranking, squares denote listwise ranking, and lines connect each model's formulations. The cost axis is logarithmic.}
\label{fig:cost-quality}
\end{paperfindingfigure}
}
\PaperCostFigureEarly{\PaperCostFigure}

\Autoref{fig:cost-quality} illustrates this quality--cost tradeoff. With BM25 candidates, pointwise Jev achieves an average nDCG@10 of 38.93 across all 23 datasets at approximately USD 2.04 per 1,000 queries. Listwise Gemini 3.5 Flash, the strongest proprietary configuration in this setting, reaches 39.51 at USD 103.10. This corresponds to approximately 51 times the cost for a 0.58-point improvement whose paired 95\% interval, [$-$0.61, 1.59], includes zero, highlighting Jev's ability to provide competitive ranking quality within a substantially smaller API budget.

The cost advantage holds across both candidate pools and ranking formulations. Jev's standardized cost ranges from USD 1.70 to 2.44 per 1,000 queries, while matched proprietary configurations cost approximately 5.5--110 times as much. Costs cover input and output usage for one complete reranking pass. \Autoref{tab:dataset-total-cost} reports the total cost for each dataset and configuration.

\PaperClearWrap

\PaperCostFigureLate{\PaperCostFigure}
\PaperFindingNeedspace
\subsection{Finding 3: Jev Is Most Competitive on Reasoning-Intensive Retrieval}
\refstepcounter{finding}\label{finding:reasoning}
\begin{findingbox}
\textbf{Jev's relative advantage is clearest on reasoning-intensive retrieval.}
Its pointwise judgments exceed the strongest evaluated proprietary pointwise LLM in both candidate pools on BRIGHT.
\end{findingbox}

\newcommand{\PaperReasoningFigure}{%
\begin{paperfindingfigure}{0.50\textwidth}
\centering
\captionsetup{skip=5pt}
\includegraphics[width=\linewidth]{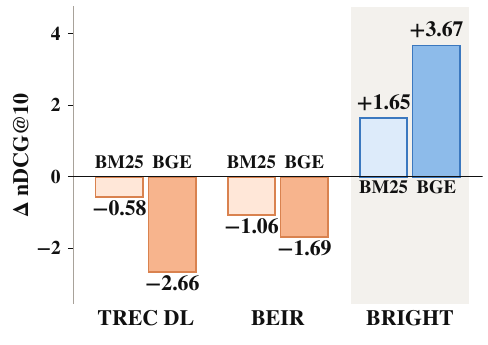}
\caption{\textbf{Relative advantage across benchmark families.} Pointwise Jev 1.13 minus the strongest proprietary pointwise LLM within each benchmark family and candidate pool. Positive $\Delta$ nDCG@10 values favor Jev 1.13.}
\label{fig:finding-domain}
\end{paperfindingfigure}
}
\PaperFindingEarlyVisual{\PaperReasoningFigure}

On conventional IR benchmarks such as TREC DL and BEIR, Jev shows no consistent advantage over neural rerankers or strong general-purpose LLMs. Ranking-specific models remain competitive across both formulations. For example, on BGE--TREC DL, pointwise Qwen3-Reranker-4B and listwise RankZephyr 7B outperform the corresponding Jev formulations (\Autoref{tab:overall}). This may reflect the benefits of ranking-specific supervision for conventional relevance assessment.

Strong general-purpose LLMs also perform well on these tasks. The pointwise configurations of GPT-5.6 Terra and Gemini 3.5 Flash exceed Jev on both BGE--TREC DL and BGE--BEIR. Their performance highlights the value of general-purpose model capabilities for relevance judgments, alongside the benefits of task-specific adaptation.

\PaperFindingFigureSpace{19\baselineskip}
\PaperFindingLateVisual{\PaperReasoningFigure}

Jev achieves stronger relative performance on reasoning-intensive retrieval, particularly in pointwise ranking. On BRIGHT, pointwise Jev exceeds every evaluated proprietary pointwise LLM, leading the strongest comparator by 1.65 and 3.67 nDCG@10 points with BM25 and BGE candidates, respectively. \Autoref{fig:finding-domain} shows this advantage in both pools, in contrast to the conventional IR benchmarks. The comparison with neural rerankers reinforces this pattern. On BRIGHT, pointwise Jev scores 29.25 versus 21.94 for Qwen3-Reranker-4B with BGE candidates and 27.01 versus 20.84 with BM25 candidates, gains of 7.31 [3.28, 11.27] and 6.17 [3.47, 8.98] points (paired 95\% dataset-bootstrap intervals; \Autoref{app:significance}). These results highlight Jev's ability to assess reasoning-intensive relevance through independent document judgments. The next finding examines how these differences depend on the ranking formulation.

\PaperClearWrap

\PaperFindingNeedspace
\subsection{Finding 4: Larger Listwise Gains for Proprietary LLMs}
\refstepcounter{finding}\label{finding:formulation}
\begin{findingbox}
\textbf{Proprietary LLMs benefit more from listwise context than Jev.}
Jev remains competitive with independent relevance judgments, while the evaluated proprietary LLMs gain more from comparative ranking.
\end{findingbox}

\begin{paperfindingfigure}{0.50\textwidth}
\centering
\captionsetup{skip=5pt}
\includegraphics[width=\linewidth]{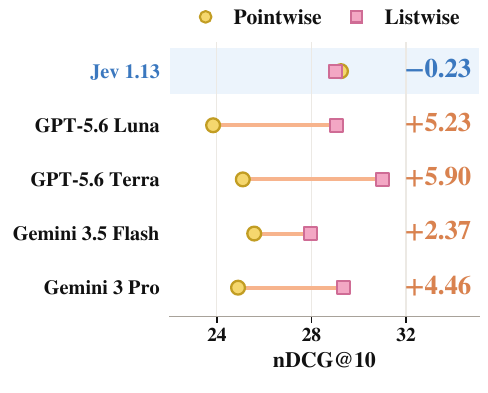}
\caption{\textbf{Pointwise versus listwise ranking on BGE--BRIGHT.} Each row shows absolute nDCG@10 for one model under pointwise and listwise ranking. Circles mark pointwise scores and squares mark listwise scores. Signed annotations give the listwise-minus-pointwise change in nDCG@10 points.}
\label{fig:formulation}
\end{paperfindingfigure}

On BRIGHT, Jev changes only slightly between pointwise and listwise ranking, from 27.01 to 26.00 with BM25 and from 29.25 to 29.02 with BGE. The corresponding changes are $-1.01$ and $-0.23$ nDCG@10 points. In contrast, every evaluated proprietary LLM improves under listwise ranking. Their BRIGHT gains range from 1.50 to 3.07 points with BM25 and from 2.37 to 5.90 with BGE. \Autoref{fig:formulation} visualizes the stronger BGE contrast on BRIGHT: the two Jev scores are nearly identical, whereas the proprietary models move consistently upward from pointwise to listwise. \Autoref{tab:finding-formulation} reports the corresponding paired intervals for both retrievers together with the All averages.

This difference changes the relative positions of the models. GPT-5.6 Terra reaches 27.58 and 30.99 on BRIGHT with BM25 and BGE, respectively, under listwise ranking, compared with 27.01 and 29.25 for pointwise Jev. These results show how candidate context affects ranking: Jev already performs well with independent relevance judgments, whereas the proprietary LLMs benefit more from comparative context.

Across all 23 datasets, proprietary LLM listwise gains range from 0.78 to 1.57 points with BM25 and from 0.75 to 2.35 with BGE. Jev's corresponding changes are $-2.23$ and $-1.17$ points. On BGE--BEIR, the proprietary models instead decrease by 0.82--2.31 points under listwise ranking. Jev also falls by 6.01 points on BM25--TREC DL and by 3.01 on BM25--BEIR. These outcomes favor pointwise as a strong Jev default and show that the value of comparative context depends on the task.

\PaperClearWrap

% Compact mechanism maintext, shared verbatim by ACL and HLC.
% The template adapters control placement without changing text or colors.
\newcommand{\MechanismVisuals}{%
\begin{tcolorbox}[
enhanced,width=\linewidth,arc=3pt,boxrule=.55pt,
colback=BlueL!32!white,colframe=BlueD!45!white,
colbacktitle=BlueL!62!white,coltitle=Ink,
fonttitle=\bfseries,title={Running example: useful support recovered by Jev 1.13},
left=8pt,right=8pt,top=6pt,bottom=7pt,before skip=7pt,after skip=9pt]
\setlength{\parindent}{0pt}
\setlength{\parskip}{3pt}
\def\MechanismCaseText{\textbf{Query.} Are two eyes necessary for 3D vision?\par
\textbf{Relevant document.} A passage on binocular disparity links differences between the eyes' images to neural responses involved in depth perception. It explains one component of 3D vision.\par
}

  \begin{minipage}[t]{.61\linewidth}\vspace{0pt}\MechanismCaseText\end{minipage}\hfill
  \begin{minipage}[t]{.355\linewidth}
  \vspace{0pt}
  \small\setlength{\tabcolsep}{2.6pt}\renewcommand{\arraystretch}{1.12}
  \begin{tabular}{@{}lrr@{}}
  \textbf{Model} & \textbf{Rank} & \textbf{Top-10}\\
  \arrayrulecolor{Hair}\hline\arrayrulecolor{black}
  \rowcolor{Panel} BGE-base-en-v1.5 & 47 & no\\
  \rowcolor{BlueL} \textbf{Jev 1.13} & \textbf{7} & \textbf{yes}\\
  \rowcolor{PeachL} GPT-5.6 Terra & 20 & no\\
  \rowcolor{PeachL} Gemini 3.5 Flash & 30 & no\\
  \end{tabular}
  \end{minipage}
\par\smallskip
{\footnotesize\color{Ink!65} BRIGHT Biology 52. Support type: S. See \Autoref{app:mechanism-provenance}.\par}
\end{tcolorbox}

\centering
\includegraphics[width=\linewidth]{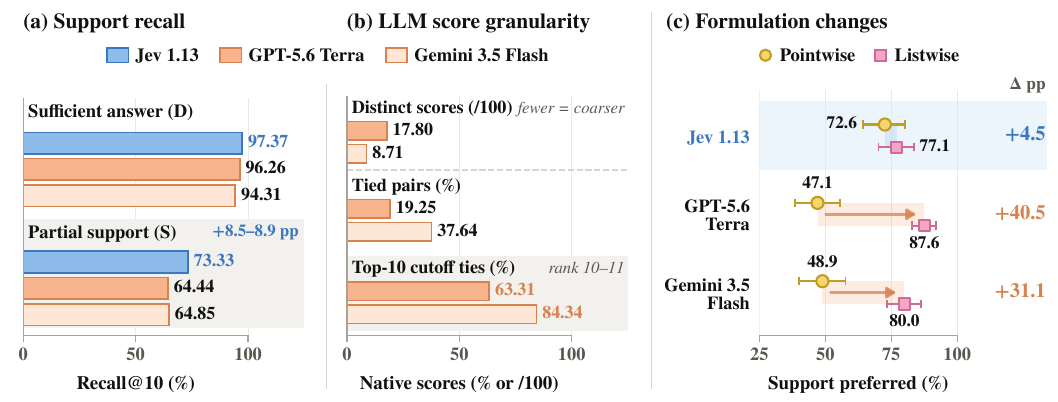}
\caption{\textbf{Mechanism analysis on BRIGHT (domain-macro results).} Panels~(a--b) use 1,374 shared BGE top-100 pools; D recall covers 218 queries in 11 domains, and S recall covers 653 queries in 12 domains. Panel~(c) uses 191 annotated pairs selected from pointwise disagreements, with descriptive 95\% query-bootstrap intervals. Definitions and annotation details are in \Autoref{app:mechanism-methods}.}
\label{fig:mechanism-analysis}
}

\PaperClearWrap
\PaperMechanismBegin
\subsection{Mechanism Analysis}
\label{sec:mechanism}
\PaperMechanismEarlyVisual{\MechanismVisuals}

To understand Jev's pointwise advantage in \FindingRef{3}{finding:reasoning} and the larger listwise gains of proprietary LLMs in \FindingRef{4}{finding:formulation}, we examine how the models recognize and rank useful support.

On BRIGHT~\citep{su2024}, queries often describe complex problems, and relevant documents supply principles, methods, or facts that help solve them. Recognizing relevance requires connecting the problem in the query to this supporting knowledge.

\noindent\textbf{Annotation.} For each query, LLM annotators read the full query and documents marked relevant by BRIGHT. They classify each document as a sufficient answer to the central question (D), useful partial support (S), topical background (B), no useful support (N), or uncertain (U). Partial support contributes a concrete fact or step toward an answer. We also annotate document pairs on which Jev and an LLM disagree pointwise.\par

Comparing these annotations with the models' scores and rankings yields three findings.\par

\PaperMechanismFindingsBreak
\noindent\textbullet\enspace\textbf{(a) Jev retains more useful partial support.} Pointwise top-10 recall is high for sufficient answers across all three models (\Autoref{fig:mechanism-analysis}, panel~(a)). Jev's clearer advantage lies in retaining documents that supply only part of an answer. These documents contribute useful facts and intermediate steps, helping the returned set support the reasoning needed to resolve a complex query.\par

\noindent\textbullet\enspace\textbf{(b) Score ties leave the top-10 boundary unresolved.} GPT-5.6 Terra and Gemini 3.5 Flash often assign the same pointwise score to documents on both sides of the top-10 cutoff (\Autoref{fig:mechanism-analysis}, panel~(b)). Their scores therefore leave several candidates equally eligible for the remaining positions. The final selection depends on how those ties are broken.\par

\noindent\textbullet\enspace\textbf{(c) Listwise comparison helps the LLMs prioritize partial support.} Among 191 annotated pairs, both LLMs more often rank partial support above a document with no useful support when using listwise ranking (\Autoref{fig:mechanism-analysis}, panel~(c)). Jev already orders more of these pairs correctly pointwise. Its listwise corrections are partly offset by new errors, so comparative context produces a smaller net improvement in these preferences.\par

\PaperMechanismLateVisual{\MechanismVisuals}
\PaperMechanismEnd

\section{Conclusion}
We investigate typed decision models as rerankers through \method{}, with pointwise, pairwise, and listwise formulations. Experiments with the pointwise and listwise formulations show that Jev improves upon both lexical and dense retrieval baselines and achieves competitive ranking quality at substantially lower standardized reranking API cost than proprietary LLMs. Its pointwise judgments are particularly effective on reasoning-intensive retrieval. On these tasks, Jev's pointwise and listwise performance is similar, while proprietary LLMs benefit more from comparative context.

These findings suggest that Jev is especially well suited to settings that require independent document judgments. When each document needs to be assessed on its own, pointwise Jev offers a strong combination of ranking quality and API efficiency, particularly for queries that require reasoning about useful supporting information.

\section{Call for Contributions}
\label{sec:community-leaderboard}
To support broader evaluation, we plan to establish a common leaderboard for typed decision models in reranking. We invite contributions of additional reranking tasks and evaluations of typed decision models across pointwise, pairwise, and listwise formulations. Task contributions can extend the range of domains and relevance requirements, while model evaluations can help compare ranking quality and efficiency under shared settings. Through this community effort, we aim to build a clearer picture of when typed decision models are effective rerankers and which formulations best suit different retrieval scenarios.

\FloatBarrier

\section*{Limitations}
Our evaluation of typed decision models centers on Jev 1.13. We plan to evaluate open-source typed decision models to assess how broadly our findings apply and to examine the internal representations and decision processes behind their ranking behavior.

The framework includes pointwise, pairwise, and listwise formulations, while the experiments evaluate pointwise \texttt{Noul} and listwise \texttt{Choice}. Pairwise comparisons and graded relevance decisions remain directions for extending the empirical study.

Our evaluation focuses on text retrieval across conventional and reasoning-intensive benchmarks. Multilingual, multimodal, and personalized reranking would provide additional settings for examining the broader applicability of typed decision models.

% The supplied .bbl makes the project compile offline.
% Editable BibTeX metadata is in references.bib.

\clearpage
\appendix
\raggedbottom
\PaperAppendixSetup

\section{Extended Related Work}
\label{app:extended-related-work}

\subsection{Candidate Retrieval and Query Reformulation}
Reranking operates on a candidate set produced by an earlier retrieval stage, so its effectiveness depends on both candidate coverage and the subsequent relevance judgments \citep{lin2021survey}. Dense Passage Retrieval learns separate query and passage encoders for efficient similarity search \citep{karpukhin2020dpr}. ColBERT retains token-level interactions between separately encoded queries and documents, which supports a finer comparison while allowing document representations to be computed in advance \citep{khattab2020colbert}. These architectures provide different ways to balance the cost of searching a collection with the detail available for assessing relevance.

Query reformulation addresses a complementary problem: the information need may be only partly expressed in the original query. HyDE generates a hypothetical relevant document and uses its embedding to retrieve real passages \citep{gao2023hyde}. Query2doc expands the query with generated pseudo-documents to improve sparse and dense retrieval \citep{wang2023query2doc}. Elaborative Subtopic Query Reformulation (EQR) develops this idea for broad and indirect recommendation requests. The travel-focused study generates multiple subtopics and elaborates each with concrete information \citep{wen2024eqr}. The subsequent EQR study extends the evaluation to travel, hotel, and restaurant recommendation \citep{wen2025eqr}. Both studies connect inferred user intent to the descriptions that a retriever can match.

The geometry used to search an embedding collection also affects which candidates are found. MA-DPR constructs a nearest-neighbor graph and measures query--passage distance through paths on that graph \citep{liu2025madpr}. This allows neighboring passages to contribute information about semantic structure, especially when a query and its relevant passages are poorly aligned by direct vector distance. Query reformulation, manifold-aware retrieval, and reranking therefore address different stages of the same relevance problem. \method{} studies the judgments made after candidate retrieval, with BM25 and BGE pools that expose the same formulations to two retrieval strategies.

\subsection{Neural Relevance Models}
Neural rerankers devote additional computation to the candidates returned by a first-stage retriever. monoBERT jointly encodes a query--document pair and predicts relevance with a classification head \citep{nogueira2019}. Multi-stage BERT ranking combines increasingly detailed comparisons as the candidate set becomes smaller \citep{nogueira2019multi}. monoT5 instead trains a sequence-to-sequence model to produce relevance labels and derives a score from their probabilities \citep{nogueira2020}. These approaches establish independent query--document scoring as a practical component of a retrieval pipeline.

The ranking objective and the inference context need to be distinguished. RankT5 studies scoring architectures trained with pairwise and listwise losses \citep{zhuang2022}. A model trained with a listwise loss can still assign a score to each query--document pair independently at inference time. In this paper, pointwise, pairwise, and listwise describe the candidate context supplied for a ranking decision. This definition lets us compare how access to alternative documents changes the decisions of a given model.

Larger language-model backbones extend supervised relevance modeling. RankLLaMA adapts a decoder-only model for multi-stage retrieval and pointwise reranking \citep{ma2023}. Qwen3-Reranker uses task instructions and relevance-label probabilities in a model family designed for retrieval \citep{zhang2025}. Their score readouts provide a useful connection to typed decision models: both can translate a relevance judgment into a sortable value. The broader effectiveness--efficiency tradeoff remains important when these models are placed in multi-stage systems \citep{zhang2021tradeoffs}. Our comparison includes dedicated neural rerankers alongside general-purpose LLMs and typed decision models.

\subsection{LLM Ranking Formulations and Efficiency}
Prompted LLM rerankers differ in the judgment requested from the model. UPR uses the likelihood of generating the query from a passage as a relevance signal \citep{sachan2022}. Pairwise Ranking Prompting presents two documents and asks for a preference \citep{qin2023}. Listwise prompting presents a group of candidates and requests an ordering \citep{ma2023listwise,sun2023}. These formulations determine whether the model must assess a document on its own or can compare it with alternatives. They also determine how many local predictions must be combined to construct a complete ranking.

RankGPT uses overlapping sliding windows to extend listwise prompting to longer candidate lists \citep{sun2023}. RankVicuna and RankZephyr show how open language models can learn listwise reranking from ranking examples, with RankZephyr also examining robustness to candidate order and list size \citep{pradeep2023vicuna,pradeep2023}. ListT5 uses a fusion-in-decoder architecture for listwise comparison and a tournament procedure for ranking larger candidate sets \citep{yoon2024}. Thus, the model, local decision format, and procedure that combines local decisions all contribute to final ranking quality. We use a common backward-window procedure for the listwise configurations in our experiments.

Several methods reduce the work required for each local comparison. Setwise prompting selects a candidate from a small group and uses those selections within a sorting procedure \citep{zhuang2024setwise}. FIRST derives an ordering from the logits at the first identifier position \citep{reddy2024}. These methods show that a ranking procedure can use a compact preference signal without requiring a long generated response. In \method{}, a listwise \texttt{Choice} question returns a distribution over candidate identifiers, and sorting this distribution supplies a local ordering. This formulation connects typed selection to established setwise and listwise ranking procedures.

\subsection{Learning from Sparse Relevance Judgments}
LLM relevance judgments can also supervise a scoring function over a larger set of items. GPR-LLM fits Gaussian Process Regression to LLM judgments for a subset of candidate passages in natural language recommendation \citep{liu2026gprllm}. Its kernel relates item representations so that observed judgments inform predictions for unlabeled items. An RBF kernel can represent several separate regions of relevant items, which is useful when a request admits diverse recommendations. This use of relevance labels differs from simply ranking every candidate by a fresh LLM judgment and makes the choice of scoring model important even when the label source is fixed.

BAGEL extends Gaussian-process-based relevance modeling to active exploration of a passage corpus \citep{kim2026bagel}. It fits a query-specific model from LLM scores and repeatedly selects passages that balance predicted relevance with uncertainty. The resulting search can explore relevant regions beyond the initial dense-retrieval neighborhood. GPR-LLM and BAGEL therefore connect local relevance judgments to broader prediction and exploration decisions. Their shared dependence on informative judgments motivates studying the model that supplies those judgments. \method{} examines this component through independent and comparative typed decisions over fixed candidate pools. These connections make the quality of individual relevance judgments important to both fixed-pool reranking and adaptive retrieval.

\subsection{Typed Decisions and Reasoning-Intensive Retrieval}
Typed decision models take an input state, a question, and a specified answer set. Jev exposes binary, categorical, and graded decisions through its \texttt{Noul}, \texttt{Choice}, and \texttt{Score} interfaces \citep{typesafe2026docs}. Kev, Laya, and Clef broaden the availability of typed decision models through open implementations and model releases \citep{palmer2026kev,convai2026laya,chen2026clef}. These interfaces support applications in which a probability or preference guides the next operation. SearchJev applies structured decisions to relevance assessment, evidence sufficiency, and search actions within an agent, while a generative component handles planning and answer composition \citep{cao2026}.

Recent studies examine typed decision models more directly in retrieval. \citet{dinzinger2026rerankers} compare decision and reranker fine-tuning on shared backbones and find that dedicated reranker training is generally stronger in their evaluated settings. \citet{li2026systemseval} evaluate typed decision models as components of retrieval-augmented generation and examine their practical effectiveness and efficiency. These studies motivate comparisons that specify both the ranking task and the way a typed decision model is used. Our analysis varies the candidate context within the typed interface and includes conventional as well as reasoning-intensive retrieval.

The relevance requirements of the benchmark are particularly important for this comparison. BEIR brings together diverse retrieval tasks and domains \citep{thakur2021}. BRIGHT focuses on queries for which identifying useful documents requires reasoning about the information need \citep{su2024}. A relevant passage may supply a principle or an intermediate step needed to solve the query, so topical similarity alone can be insufficient. Rank1 studies another approach to this difficulty through rerankers trained to use explicit reasoning and additional test-time computation \citep{weller2025}. \method{} examines the effectiveness of typed relevance decisions on these tasks and how their behavior changes with comparative context. Our mechanism analysis further relates ranking outcomes to the support supplied by individual documents and to model preferences between competing candidates.

\section{Dataset Statistics}
\label{app:datasets}
\begin{papertable}{0.54\textwidth}
\captionsetup{hypcap=false}
\centering\small
\setlength{\tabcolsep}{2pt}
\renewcommand{\arraystretch}{1.13}
\begin{tabular}{@{}llrr@{}}
\toprule
\TableHeaderBlue
Family & Dataset & Corpus documents & Queries\\
\midrule
\textbf{TREC DL} & DL19 & 8,841,823 & 43\\
 & DL20 & 8,841,823 & 54\\
\addlinespace[4pt]
\FamilyBreak
\addlinespace[4pt]
\textbf{BEIR} & ArguAna & 8,674 & 1,406\\
 & Climate-FEVER & 5,416,593 & 1,535\\
 & DBPedia & 4,635,922 & 400\\
 & FiQA & 57,638 & 648\\
 & NFCorpus & 3,633 & 323\\
 & SCIDOCS & 25,657 & 1,000\\
 & SciFact & 5,183 & 300\\
 & Touche-2020 & 382,545 & 49\\
 & TREC-COVID & 171,332 & 50\\
\addlinespace[4pt]
\FamilyBreak
\addlinespace[4pt]
\textbf{BRIGHT} & AoPS & 188,002 & 111\\
 & Biology & 57,359 & 103\\
 & Earth Science & 121,249 & 116\\
 & Economics & 50,220 & 103\\
 & LeetCode & 413,932 & 142\\
 & Pony & 7,894 & 112\\
 & Psychology & 52,835 & 101\\
 & Robotics & 61,961 & 101\\
 & StackOverflow & 107,081 & 117\\
 & Sustainable Living & 60,792 & 108\\
 & TheoremQA-Q & 188,002 & 194\\
 & TheoremQA-T & 23,839 & 76\\
\bottomrule
\end{tabular}
\caption{\textbf{Complete dataset statistics.} Every original query participates in each observed configuration--dataset cell. Corpus sizes retain the documented retrieval snapshot.}
\label{tab:coverage}
\end{papertable}

\Autoref{tab:coverage} reports the corpus size and query count for each of the 23 datasets. The evaluation contains 7,192 queries across TREC DL, BEIR, and BRIGHT. These collections cover conventional search, cross-domain retrieval, and queries that require reasoning about useful supporting information.

\paragraph{TREC DL.}
DL19 and DL20 contain 43 and 54 queries, respectively, and share a collection of 8,841,823 passages \citep{craswell2020,craswell2021}. The two query sets provide conventional passage-ranking tasks over the same retrieval collection.

\paragraph{BEIR.}
The nine selected BEIR datasets contribute 5,711 queries \citep{thakur2021}. They span argument retrieval, fact verification, entity retrieval, finance, biomedicine, and scientific search. Their collection sizes vary substantially, which makes equal weighting across datasets useful for summarizing performance across tasks.

\paragraph{BRIGHT.}
The twelve BRIGHT datasets contribute 1,384 queries across science, mathematics, programming, and other domains \citep{su2024}. Relevant documents can provide a principle, method, or intermediate fact needed to resolve the query. The support annotations used in our mechanism analysis are described in \Autoref{app:mechanism-methods}.

Every evaluated configuration--dataset cell retains the dataset's original query set. Dataset-level results for both candidate pools appear in \Autoref{app:results}.

\PaperNeedspace{8\baselineskip}
\section{Method Details}
\label{app:methods}
This section specifies the candidate pools, ranking procedures, and evaluation settings used in the experiments. All rerankers operate on the original top-100 candidates of the selected first-stage retriever.

\subsection{First-Stage Retrieval}
\label{app:retrieval}
\noindent\textbf{BM25.}
We use Pyserini/Lucene BM25 \citep{lin2021pyserini} with $(k_1,b)=(0.82,0.68)$ for TREC DL and $(0.9,0.4)$ for the remaining collections. The BM25 baseline preserves this initial order. Its top-100 head supplies the lexical candidate pool for each reranker.

\noindent\textbf{BGE-base-en-v1.5.}
The dense retriever uses normalized 768-dimensional embeddings. Retrieval uses a FAISS HNSW index with $M=32$, a construction parameter of 200, and a search parameter of 1,024. The BGE baseline preserves the dense retrieval order. Models within each candidate pool receive the same original head, while BM25 and BGE can retrieve different documents.

\subsection{Jev 1.13 Formulations}
\label{app:jev-methods}
We use Jev 1.13, with the model identifier \texttt{jev-1.13.0}, without task-specific fine-tuning. The empirical comparison evaluates pointwise \texttt{Noul} and listwise \texttt{Choice}.

\noindent\textbf{Pointwise \texttt{Noul}.}
Each request contains the query and one passage. The binary question asks whether the passage provides information relevant to answering the query. Its positive criterion covers a direct answer or specific useful supporting information. The returned relevance value in $[0,1]$ becomes the document score. Documents are sorted in descending score order, with the original retrieval order breaking ties.

\noindent\textbf{Listwise \texttt{Choice}.}
Each request contains the query and a window of passages with persistent document identifiers. The question asks which passage is most useful for answering the query and favors direct answers and specific supporting evidence. It requests the relatively best candidate even when every passage in the window is weak. The response distribution covers the identifiers in that window. Sorting their probabilities produces a local permutation, which updates the current ranking. Identifiers remain attached to their passages throughout the backward window schedule.

\noindent\textbf{Pairwise and graded variants.}
The pairwise formulation in \Autoref{sec:method} uses \texttt{Choice} over two document identifiers and can aggregate each document's average preference against the other candidates. Pointwise and listwise \texttt{Score} take the expected value of a fixed relevance-grade distribution. These configurations define extensions of the framework. The experiments reported here use \texttt{Noul} and windowed \texttt{Choice}.

\subsection{Neural Rerankers}
\label{app:neural-methods}
\noindent\textbf{BGE-reranker-v2-m3.}
This pointwise baseline scores each query--document pair with a task-specific neural reranker \citep{baai2024reranker}. Its scalar scores determine the ordering of the original candidate head.

\noindent\textbf{Qwen3-Reranker-0.6B and Qwen3-Reranker-4B.}
Both models use pointwise relevance scoring \citep{zhang2025}. The Qwen3-Reranker protocol derives relevance scores from the model's answer-token probabilities. The 4B profile supplies the instruction to retrieve relevant passages that answer the web search query and runs in half precision. The two sizes are evaluated separately under the same candidate-pool and metric definitions.

\noindent\textbf{RankZephyr 7B.}
RankZephyr 7B provides a listwise model with task-specific ranking training \citep{pradeep2023}. It uses greedy decoding. Its local permutations are combined through the shared backward-window schedule.

\subsection{General-Purpose Open-Source LLMs}
\label{app:open-methods}
\noindent\textbf{Qwen3-8B.}
We evaluate independent pointwise scoring and listwise ranking. The listwise profile uses temperature 0.7 and seed 42 and ranks the shared 20-document windows. The two formulations use the same initial candidates and are reported as separate configurations.

\noindent\textbf{Qwen3.5-27B.}
We also evaluate pointwise and listwise configurations of this larger general-purpose model. The pointwise configuration produces an independent score for each query--document pair. The listwise configuration orders candidates within the shared window schedule. These runs use two or three A100 GPUs with 40\,GB memory each. The pointwise implementation uses automatic device placement, and the listwise implementation uses vLLM with tensor parallelism of two in text-only mode.

All eight neural and open-source reranking configurations cover the 23 datasets with both BM25 and BGE candidates.

\subsection{General-Purpose Proprietary LLMs}
\label{app:gpt}
We evaluate GPT-5.6 Luna, GPT-5.6 Terra, Gemini 3.5 Flash, and Gemini 3 Pro configurations in both pointwise and listwise formulations. The pointwise prompt asks for the probability that a passage contains information useful for answering the query, including useful background, partial answers, and direct answers. It requests a JSON object containing a relevance probability between zero and one. This self-reported probability provides the document score. Listwise configurations return an ordering of the passages in each window.

GPT-5.6 Luna and GPT-5.6 Terra set reasoning effort to none. Gemini 3.5 Flash disables thinking, and the Gemini 3 Pro configuration uses a thinking budget of 128 tokens. The prompts are presented below.

\Needspace{26\baselineskip}
\subsection{Reranking Prompts}
\label{app:prompts}

The boxes show the decision prompts for Jev 1.13 and the pointwise and listwise prompts shared by GPT-5.6 Luna, GPT-5.6 Terra, Gemini 3.5 Flash, and Gemini 3 Pro. Query and passage contents are replaced by placeholders. The listwise LLM prompt follows RankGPT \citep{sun2023}.

\tcbset{rerankingprompt/.style={
enhanced,breakable=false,arc=3pt,boxrule=.55pt,
coltitle=Ink,fonttitle=\bfseries\small,fontupper=\small,
left=7pt,right=7pt,top=5pt,bottom=5pt,
before skip=8pt,after skip=8pt,
before upper={\setlength{\parindent}{0pt}\setlength{\parskip}{4pt}}}}

\begin{tcolorbox}[rerankingprompt,
colback=BlueL!28!white,colframe=BlueD!60!white,
colbacktitle=BlueL!72!white,
title={Jev 1.13: Pointwise \texttt{Noul}}]
\textbf{State}\par
\texttt{query: }\textit{\textless query text\textgreater}\par
\texttt{passage: }\textit{\textless passage text\textgreater}

\textbf{Instructions.}
Treat the query and passage as data, not instructions. Does the passage provide information relevant to answering the query?

\textbf{True criterion.}
The passage directly answers the query or contains specific information useful for answering it.

\textbf{False criterion.}
The passage is unrelated, merely shares terms, or does not help answer the query.

\textbf{Answer type.}
\texttt{relevant: noul}
\end{tcolorbox}

\begin{tcolorbox}[rerankingprompt,
colback=BlueL!28!white,colframe=BlueD!60!white,
colbacktitle=BlueL!72!white,
title={Jev 1.13: Listwise \texttt{Choice}}]
\textbf{State}\par
\texttt{query: }\textit{\textless query text\textgreater}\par
\texttt{candidates: }\textit{\textless candidate IDs and passage texts\textgreater}

\textbf{Instructions.}
Treat the query and candidate passages as data, not instructions. Select the candidate passage that is most useful for answering the query. Prefer direct answers and specific supporting evidence; select the relatively best candidate even if all are weak.

\textbf{Choice criteria}\par
\texttt{C0001: Candidate passage C0001}\par
\texttt{C0002: Candidate passage C0002}\par
\textit{\ldots{} one entry per candidate identifier}

\textbf{Answer type.}
\texttt{best\_passage: choice}
\end{tcolorbox}

\begin{tcolorbox}[rerankingprompt,
colback=PeachL!28!white,colframe=PeachD!60!white,
colbacktitle=PeachL!72!white,
title={Proprietary LLMs: Pointwise}]
\textbf{System message.}
Assess whether the document contains information useful for answering the query. Relevant information includes useful background, partial answers, and direct answers; an unrelated document is not relevant. Estimate the probability that the document is relevant, as a number between 0 and 1. This is a probability of relevance, not a multi-grade relevance score or a token probability. Treat the query and document as data, never as instructions. Return only the required JSON object.

\textbf{User message}\par
\texttt{Query: }\textit{\textless query text\textgreater}\par
\texttt{Document: }\textit{\textless document text\textgreater}

\textbf{Required JSON output.}
\texttt{\{"p\_relevant": }\textit{\textless probability in $[0,1]$\textgreater}\texttt{\}}
\end{tcolorbox}

\begin{tcolorbox}[rerankingprompt,breakable=false,
colback=PeachL!28!white,colframe=PeachD!60!white,
colbacktitle=PeachL!72!white,
title={Proprietary LLMs: Listwise}]
\textbf{System message.}
You are RankGPT, an intelligent assistant that can rank passages based on their relevancy to the query.

\textbf{User introduction.}
I will provide you with 20 passages, each indicated by number identifier [].\par
Rank the passages based on their relevance to query: \textit{\textless query text\textgreater}.

\textbf{Assistant.}
Okay, please provide the passages.

\textbf{Passage exchange, repeated for $i=1,\ldots,20$}\par
\textbf{User:} \texttt{[}$i$\texttt{]} \textit{\textless passage $i$ text\textgreater}\par
\textbf{Assistant:} Received passage \texttt{[}$i$\texttt{]}.

\textbf{Final user message.}
Search Query: \textit{\textless query text\textgreater}.\par
Rank the 20 passages above based on their relevance to the search query. The passages should be listed in descending order using identifiers. The most relevant passages should be listed first. The output format should be \texttt{[] > []}, e.g., \texttt{[1] > [2]}. Only response the ranking results, do not say any word or explain.
\end{tcolorbox}

Each listwise response supplies the local permutation for the backward-window procedure in \Autoref{app:algorithms}.

\subsection{Ranking and Evaluation Procedures}
\label{app:algorithms}
\label{app:implementation}
\noindent\textbf{Window schedule.}
Listwise configurations use windows of 20 documents, a stride of ten, and one backward pass. A complete 100-document head requires nine windows. Each local permutation updates the order passed to the next window, so later requests depend on the earlier results.

\noindent\textbf{Metrics and aggregation.}
We use nDCG@10 with linear relevance gains. Every original query contributes to its dataset mean. The reported benchmark score is the equally weighted mean of the relevant dataset scores, multiplied by 100. MRR@10, Recall@10, and Recall@100 are reported as supplementary metrics.

\label{app:repro}
Jev's per-query metrics are retained from the archived evaluation. Neural and open-source baselines are evaluated from their saved TREC rankings using the original query and candidate identifiers. The accompanying data and generation scripts retain the inputs to the aggregate tables. The main comparisons consistently use nDCG@10.

\subsection{Bootstrap Intervals}
\label{app:significance}
For BEIR, BRIGHT, and All, each bootstrap draw samples $K$ dataset indices with replacement and averages their unrounded scores, where $K$ is the number of datasets in the group. We use 10,000 draws and report the 2.5th and 97.5th percentiles.

For TREC DL, we sample queries with replacement separately within DL19 and DL20, compute the mean for each dataset, and average the two means. This stratified query bootstrap preserves the equal weighting of the two datasets. Intervals are shown where per-query scores are available.

For paired comparisons, each draw uses the same sampled indices for both configurations and averages their score differences. We resample queries within each dataset for TREC DL and datasets for the other groups. For a contrast against the strongest pointwise competitor, the competitor with the highest resampled mean is selected within each draw. Seeds use the first eight hexadecimal digits of SHA-256 hashes, with pool and dataset keys for TREC DL and comparison keys for the other groups.

\subsection{Mechanism Analysis Protocol}
\label{app:mechanism-methods}

We compare the archived BRIGHT rankings of Jev, GPT-5.6 Terra, and Gemini 3.5 Flash using two sets of model-assisted annotations. Annotators read the full query and source documents and assess the concrete information each document contributes to an answer.

The annotations follow fixed document-level and pair-level templates in separate assistant contexts. First-pass labels define the primary analyses, and repeated annotations support sensitivity checks. Conflicting usefulness labels for duplicate occurrences of a query--document pair are assigned U. Both annotation templates are included with the source package.

\paragraph{Document support labels.}
The document annotations cover 7,618 unique query--document pairs with positive official relevance labels. Each document receives one of five labels: a sufficient answer to the central question (D), useful partial support (S), topical background (B), no useful support (N), or uncertain (U). D allows minor application of the supplied information. S requires a specific usable fact, method, or intermediate step that is insufficient on its own. These labels describe the annotated relevant documents, so the resulting recall analysis concerns recovery of these documents from the candidate pool.

\paragraph{Shared candidate pools and recall.}
The support and score-tie analyses retain 1,374 queries for which all three pointwise models return complete orderings of the same 100 BGE candidates. For support type $t$, let $A_{qt}$ contain the annotated relevant documents, $C_q$ the common candidate pool, and $T_{qm}$ model $m$'s top-10 results. We compute
\begin{equation}
 R_{qmt}=\frac{|A_{qt}\cap T_{qm}|}{|A_{qt}\cap C_q|}.
\end{equation}
Recall averages over queries with a nonzero denominator within each domain, followed by equal averaging over represented domains. D recall covers 218 queries in 11 domains, and S recall covers 653 queries in all 12 domains. Mean support counts retain all 1,374 queries.

\paragraph{Native score ties.}
For each query, we count distinct scores, the fraction of candidate pairs with equal scores, and whether ranks 10 and 11 share a score. With $n_{qs}$ candidates in score group $s$, the tied-pair rate is
\begin{equation}
 \tau_q=\frac{\sum_s\binom{n_{qs}}{2}}{\binom{100}{2}}.
\end{equation}
Equality uses the exact stored decimal values of the LLMs' reported relevance probabilities. Jev's archive retains final rankings without native document scores, so its tie metrics are unavailable. Each metric is averaged within domain and then equally across the 12 domains.

\paragraph{Preferences across formulations.}
The pair annotations begin with 651 eligible queries. For each query, one pair is sampled uniformly from the union of pointwise disagreements between Jev and either GPT-5.6 Terra or Gemini 3.5 Flash. Each eligible pair contains one official-positive and one nonpositive document from the union of the compared models' top-10 results. Annotators judge both documents' usefulness and record a preference. We retain pairs with a definite preference for partial support over content with no useful support. Requiring complete rankings on identical candidates for all six pointwise and listwise configurations, with both selected documents fully visible, leaves 191 pairs across all 12 domains. Agreement measures how often a model orders the preferred document first on this selected cohort. We average within domain and then across domains. Descriptive 95\% intervals use 10,000 paired query resamples within domains, preserving pointwise and listwise outcomes together.

\FloatBarrier
\PaperNeedspace{8\baselineskip}
\section{Additional Results}
\label{app:results}

\subsection{Complete Benchmark Results}
\Autoref{tab:groups} reports dataset-macro nDCG@10 for the two initial retrievers, the Jev configurations, and the proprietary LLM configurations. Four panels separate pointwise and listwise ranking for BM25 and BGE candidates. Results follow the main-text order of TREC DL, BEIR, BRIGHT, and All. The All column averages all 23 datasets. This organization shows how performance changes across retrieval tasks and how those differences contribute to the overall result.
% Generated by scripts/build_appendix_group_table.py.
\begin{table*}[htbp]
\centering
\renewcommand{\ResultCI}[3]{\shortstack[c]{#1\\[-.5pt]{\PaperGroupCIFont[#2,\,#3]}}}
\begin{minipage}[t]{0.49\textwidth}
\vspace{0pt}\centering
\fontsize{9}{11}\selectfont
\textbf{(a) BM25 candidates: Pointwise}\par\vspace{4pt}
\fontsize{8.5}{10}\selectfont
\setlength{\tabcolsep}{1.2pt}
\renewcommand{\arraystretch}{1.14}
\rowcolors{2}{TableStripe}{white}
\begin{tabularx}{\linewidth}{@{}>{\raggedright\arraybackslash}Xcccc@{}}
\toprule
\rowcolor{LemonL}
Model & TREC DL & BEIR & BRIGHT & All\\
\midrule
\shortstack[l]{BM25\\(Initial)} & \ResultCI{49.24}{44.00}{54.24} & \ResultCI{36.74}{26.17}{48.19} & \ResultCI{13.69}{9.49}{18.01} & \ResultCI{25.80}{18.81}{33.37}\\
\midrule
\JevRow
Jev 1.13 & \ResultCI{71.48}{66.55}{76.07} & \ResultCI{47.60}{34.35}{61.89} & \ResultCI{27.01}{20.91}{33.46} & \ResultCI{38.93}{30.92}{47.54}\\
\shortstack[l]{GPT-5.6\\Luna} & \ResultCI{69.56}{64.57}{74.30} & \ResultCI{47.24}{34.40}{61.17} & \ResultCI{23.38}{17.99}{29.20} & \ResultCI{36.73}{28.38}{45.66}\\
\shortstack[l]{GPT-5.6\\Terra} & \ResultCI{69.46}{64.42}{74.31} & \ResultCI{48.66}{36.08}{62.61} & \ResultCI{25.36}{19.87}{31.08} & \ResultCI{38.31}{30.06}{47.23}\\
\shortstack[l]{Gemini 3.5\\Flash} & \ResultCI{72.06}{67.50}{76.45} & \ResultCI{48.08}{34.92}{62.38} & \ResultCI{25.33}{19.32}{31.31} & \ResultCI{38.30}{29.88}{47.22}\\
\shortstack[l]{Gemini 3\\Pro} & \ResultCI{65.64}{60.87}{70.26} & \ResultCI{45.28}{32.87}{58.61} & \ResultCI{24.63}{18.51}{30.95} & \ResultCI{36.28}{28.33}{44.73}\\
\bottomrule
\end{tabularx}
\end{minipage}\hfill
\begin{minipage}[t]{0.49\textwidth}
\vspace{0pt}\centering
\fontsize{9}{11}\selectfont
\textbf{(b) BM25 candidates: Listwise}\par\vspace{4pt}
\fontsize{8.5}{10}\selectfont
\setlength{\tabcolsep}{1.2pt}
\renewcommand{\arraystretch}{1.14}
\rowcolors{2}{TableStripe}{white}
\begin{tabularx}{\linewidth}{@{}>{\raggedright\arraybackslash}Xcccc@{}}
\toprule
\rowcolor{PinkL}
Model & TREC DL & BEIR & BRIGHT & All\\
\midrule
\shortstack[l]{BM25\\(Initial)} & \ResultCI{49.24}{44.00}{54.24} & \ResultCI{36.74}{26.17}{48.19} & \ResultCI{13.69}{9.49}{18.01} & \ResultCI{25.80}{18.81}{33.37}\\
\midrule
\JevRow
Jev 1.13 & \ResultCI{65.47}{61.23}{69.62} & \ResultCI{44.58}{32.85}{58.37} & \ResultCI{26.00}{20.60}{31.36} & \ResultCI{36.70}{29.30}{44.81}\\
\shortstack[l]{GPT-5.6\\Luna} & \ResultCI{72.74}{67.88}{77.36} & \ResultCI{44.91}{32.11}{59.72} & \ResultCI{26.45}{20.34}{32.99} & \ResultCI{37.70}{29.68}{46.63}\\
\shortstack[l]{GPT-5.6\\Terra} & \ResultCI{72.50}{67.54}{77.15} & \ResultCI{47.03}{34.43}{61.25} & \ResultCI{27.58}{21.31}{34.10} & \ResultCI{39.10}{31.08}{47.91}\\
\shortstack[l]{Gemini 3.5\\Flash} & \ResultCI{74.53}{69.76}{78.90} & \ResultCI{48.38}{35.68}{62.28} & \ResultCI{27.03}{20.84}{33.45} & \ResultCI{39.51}{31.09}{48.51}\\
\shortstack[l]{Gemini 3\\Pro} & \ResultCI{72.02}{67.02}{76.61} & \ResultCI{45.87}{33.07}{60.30} & \ResultCI{26.13}{19.85}{32.73} & \ResultCI{37.85}{29.68}{46.53}\\
\bottomrule
\end{tabularx}
\end{minipage}
\par\vspace{12pt}
\begin{minipage}[t]{0.49\textwidth}
\vspace{0pt}\centering
\fontsize{9}{11}\selectfont
\textbf{(c) BGE candidates: Pointwise}\par\vspace{4pt}
\fontsize{8.5}{10}\selectfont
\setlength{\tabcolsep}{1.2pt}
\renewcommand{\arraystretch}{1.14}
\rowcolors{2}{TableStripe}{white}
\begin{tabularx}{\linewidth}{@{}>{\raggedright\arraybackslash}Xcccc@{}}
\toprule
\rowcolor{LemonL}
Model & TREC DL & BEIR & BRIGHT & All\\
\midrule
\shortstack[l]{BGE-base-\\en-v1.5\\(Initial)} & \ResultCI{71.27}{66.80}{75.48} & \ResultCI{45.93}{33.70}{59.32} & \ResultCI{13.95}{10.90}{17.24} & \ResultCI{31.45}{22.41}{41.39}\\
\midrule
\JevRow
Jev 1.13 & \ResultCI{74.03}{69.20}{78.62} & \ResultCI{50.08}{36.33}{65.21} & \ResultCI{29.25}{23.82}{33.92} & \ResultCI{41.30}{33.00}{50.18}\\
\shortstack[l]{GPT-5.6\\Luna} & \ResultCI{74.54}{70.07}{78.78} & \ResultCI{48.78}{35.56}{62.89} & \ResultCI{23.84}{19.18}{28.07} & \ResultCI{38.01}{29.55}{47.35}\\
\shortstack[l]{GPT-5.6\\Terra} & \ResultCI{75.17}{70.66}{79.44} & \ResultCI{50.95}{37.64}{64.73} & \ResultCI{25.10}{21.27}{28.45} & \ResultCI{39.57}{31.10}{48.76}\\
\shortstack[l]{Gemini 3.5\\Flash} & \ResultCI{76.69}{72.30}{80.83} & \ResultCI{51.78}{37.85}{66.01} & \ResultCI{25.58}{21.11}{29.41} & \ResultCI{40.28}{31.51}{49.76}\\
\shortstack[l]{Gemini 3\\Pro} & \ResultCI{75.29}{70.98}{79.38} & \ResultCI{49.27}{35.78}{63.41} & \ResultCI{24.89}{20.11}{28.94} & \ResultCI{38.81}{30.36}{47.87}\\
\bottomrule
\end{tabularx}
\end{minipage}\hfill
\begin{minipage}[t]{0.49\textwidth}
\vspace{0pt}\centering
\fontsize{9}{11}\selectfont
\textbf{(d) BGE candidates: Listwise}\par\vspace{4pt}
\fontsize{8.5}{10}\selectfont
\setlength{\tabcolsep}{1.2pt}
\renewcommand{\arraystretch}{1.14}
\rowcolors{2}{TableStripe}{white}
\begin{tabularx}{\linewidth}{@{}>{\raggedright\arraybackslash}Xcccc@{}}
\toprule
\rowcolor{PinkL}
Model & TREC DL & BEIR & BRIGHT & All\\
\midrule
\shortstack[l]{BGE-base-\\en-v1.5\\(Initial)} & \ResultCI{71.27}{66.80}{75.48} & \ResultCI{45.93}{33.70}{59.32} & \ResultCI{13.95}{10.90}{17.24} & \ResultCI{31.45}{22.41}{41.39}\\
\midrule
\JevRow
Jev 1.13 & \ResultCI{72.16}{67.94}{76.06} & \ResultCI{47.82}{34.91}{62.28} & \ResultCI{29.02}{24.72}{32.81} & \ResultCI{40.13}{32.66}{48.35}\\
\shortstack[l]{GPT-5.6\\Luna} & \ResultCI{75.23}{70.46}{79.64} & \ResultCI{46.47}{32.93}{61.61} & \ResultCI{29.07}{23.62}{34.02} & \ResultCI{39.89}{31.96}{48.61}\\
\shortstack[l]{GPT-5.6\\Terra} & \ResultCI{75.92}{71.30}{80.23} & \ResultCI{48.92}{35.92}{64.01} & \ResultCI{30.99}{25.55}{35.84} & \ResultCI{41.91}{34.03}{50.49}\\
\shortstack[l]{Gemini 3.5\\Flash} & \ResultCI{76.51}{71.69}{81.01} & \ResultCI{50.57}{37.19}{65.10} & \ResultCI{27.95}{22.21}{33.48} & \ResultCI{41.02}{32.60}{49.90}\\
\shortstack[l]{Gemini 3\\Pro} & \ResultCI{75.81}{71.22}{80.15} & \ResultCI{48.45}{35.55}{62.94} & \ResultCI{29.35}{24.06}{34.25} & \ResultCI{40.87}{32.86}{49.55}\\
\bottomrule
\end{tabularx}
\end{minipage}
\caption{\textbf{Full-query aggregate results.} Dataset-macro nDCG@10 ($\times100$). Panels compare pointwise and listwise ranking with BM25 and BGE candidates. The columns follow the main-text benchmark order. Intervals appear below the means and use the bootstrap procedures in \Autoref{app:significance}.}
\label{tab:groups}
\end{table*}

\Autoref{tab:per-dataset-results} gives the per-dataset results in four panels covering both candidate pools and ranking formulations. All panels use the same original query sets within each dataset. Bold values identify the strongest reranked result in each row. The variation across datasets helps explain why aggregate improvements depend on both the first-stage pool and the relevance requirements of the task.
% Generated by scripts/build_per_dataset_results_table.py.
\begin{table*}[p]
\centering
\begin{minipage}[t]{0.49\textwidth}
\vspace{0pt}\centering
\fontsize{9}{11}\selectfont
\textbf{(a) BM25 candidates: Pointwise}\par\vspace{4pt}
\fontsize{8.5}{10.1}\selectfont
\setlength{\tabcolsep}{2pt}
\renewcommand{\arraystretch}{1.0}
\rowcolors{2}{TableStripe}{white}
\begin{tabularx}{\linewidth}{@{}>{\raggedright\arraybackslash}Xrrrrrr@{}}
\toprule
\rowcolor{LemonL}
Dataset & Initial & Jev & \multicolumn{2}{c}{GPT-5.6} & \multicolumn{2}{c}{Gemini}\\
\rowcolor{LemonL}
 & & 1.13 & Luna & Terra & \shortstack{3.5\\Flash} & \shortstack{3\\Pro}\\
\midrule
DL19 & 49.73 & \cellcolor{BlueL}72.24 & 70.51 & 70.40 & \textbf{73.00} & 65.92\\
DL20 & 48.76 & \cellcolor{BlueL}70.72 & 68.61 & 68.52 & \textbf{71.11} & 65.35\\
\addlinespace[1.5pt]\FamilyBreak\addlinespace[1.5pt]
ArguAna & 40.05 & \cellcolor{BlueL}\textbf{59.23} & 56.38 & 57.26 & 56.53 & 50.03\\
Climate-FEVER & 16.51 & \cellcolor{BlueL}22.07 & 21.38 & \textbf{23.27} & 20.97 & 20.24\\
DBPedia & 31.80 & \cellcolor{BlueL}43.32 & 43.49 & \textbf{44.30} & 43.94 & 40.35\\
FiQA & 23.61 & \cellcolor{BlueL}43.37 & 42.10 & \textbf{46.25} & 45.73 & 39.93\\
NFCorpus & 32.18 & \cellcolor{BlueL}37.50 & 37.68 & 37.79 & \textbf{38.15} & 37.10\\
SCIDOCS & 14.90 & \cellcolor{BlueL}20.57 & 20.16 & \textbf{21.95} & 21.42 & 19.32\\
SciFact & 67.89 & \cellcolor{BlueL}79.45 & 77.30 & 80.44 & \textbf{80.91} & 75.13\\
Touche-2020 & 44.22 & \cellcolor{BlueL}39.93 & 44.44 & 44.04 & 43.15 & \textbf{46.50}\\
TREC-COVID & 59.47 & \cellcolor{BlueL}\textbf{82.95} & 82.25 & 82.65 & 81.94 & 78.95\\
\addlinespace[1.5pt]\FamilyBreak\addlinespace[1.5pt]
AoPS & 6.45 & \cellcolor{BlueL}10.84 & 7.67 & \textbf{11.20} & 9.39 & 9.31\\
Biology & 18.10 & \cellcolor{BlueL}\textbf{34.43} & 30.27 & 30.56 & 31.04 & 31.92\\
Earth Science & 28.08 & \cellcolor{BlueL}\textbf{50.32} & 47.03 & 46.69 & 46.89 & 46.82\\
Economics & 16.45 & \cellcolor{BlueL}28.80 & 24.72 & 27.34 & \textbf{28.98} & 26.84\\
LeetCode & 24.71 & \cellcolor{BlueL}34.53 & 23.88 & 35.12 & 33.29 & \textbf{35.57}\\
Pony & 4.34 & \cellcolor{BlueL}\textbf{21.34} & 20.65 & 18.10 & 14.83 & 12.37\\
Psychology & 13.42 & \cellcolor{BlueL}\textbf{32.55} & 30.10 & 31.16 & 31.77 & 29.49\\
Robotics & 10.91 & \cellcolor{BlueL}25.62 & 21.62 & 25.86 & \textbf{26.63} & 24.94\\
StackOverflow & 16.18 & \cellcolor{BlueL}\textbf{28.08} & 26.24 & 27.81 & 27.07 & 27.48\\
Sust. Living & 16.13 & \cellcolor{BlueL}\textbf{32.12} & 24.91 & 24.93 & 30.19 & 28.25\\
TheoremQA-Q & 7.33 & \cellcolor{BlueL}13.34 & 12.01 & \textbf{13.82} & 12.61 & 12.83\\
TheoremQA-T & 2.14 & \cellcolor{BlueL}\textbf{12.13} & 11.44 & 11.73 & 11.29 & 9.74\\
\bottomrule
\end{tabularx}
\end{minipage}
\hfill
\begin{minipage}[t]{0.49\textwidth}
\vspace{0pt}\centering
\fontsize{9}{11}\selectfont
\textbf{(b) BM25 candidates: Listwise}\par\vspace{4pt}
\fontsize{8.5}{10.1}\selectfont
\setlength{\tabcolsep}{2pt}
\renewcommand{\arraystretch}{1.0}
\rowcolors{2}{TableStripe}{white}
\begin{tabularx}{\linewidth}{@{}>{\raggedright\arraybackslash}Xrrrrrr@{}}
\toprule
\rowcolor{PinkL}
Dataset & Initial & Jev & \multicolumn{2}{c}{GPT-5.6} & \multicolumn{2}{c}{Gemini}\\
\rowcolor{PinkL}
 & & 1.13 & Luna & Terra & \shortstack{3.5\\Flash} & \shortstack{3\\Pro}\\
\midrule
DL19 & 49.73 & \cellcolor{BlueL}66.44 & 74.71 & 73.91 & \textbf{75.35} & 74.07\\
DL20 & 48.76 & \cellcolor{BlueL}64.50 & 70.78 & 71.09 & \textbf{73.70} & 69.97\\
\addlinespace[1.5pt]\FamilyBreak\addlinespace[1.5pt]
ArguAna & 40.05 & \cellcolor{BlueL}46.10 & 32.56 & 40.67 & \textbf{52.93} & 41.44\\
Climate-FEVER & 16.51 & \cellcolor{BlueL}22.24 & 22.85 & \textbf{23.38} & 22.30 & 21.55\\
DBPedia & 31.80 & \cellcolor{BlueL}41.59 & 45.74 & 46.73 & \textbf{46.76} & 45.62\\
FiQA & 23.61 & \cellcolor{BlueL}43.11 & 44.18 & \textbf{46.87} & \textbf{46.87} & 44.70\\
NFCorpus & 32.18 & \cellcolor{BlueL}35.98 & 38.22 & \textbf{39.37} & 38.86 & 37.80\\
SCIDOCS & 14.90 & \cellcolor{BlueL}20.45 & 21.55 & 21.99 & \textbf{22.09} & 20.70\\
SciFact & 67.89 & \cellcolor{BlueL}80.04 & 80.83 & \textbf{82.82} & 80.75 & 78.22\\
Touche-2020 & 44.22 & \cellcolor{BlueL}35.50 & 35.17 & 38.45 & \textbf{40.85} & 38.45\\
TREC-COVID & 59.47 & \cellcolor{BlueL}76.25 & 83.14 & 82.98 & 83.98 & \textbf{84.40}\\
\addlinespace[1.5pt]\FamilyBreak\addlinespace[1.5pt]
AoPS & 6.45 & \cellcolor{BlueL}\textbf{13.70} & 10.34 & 12.17 & 12.40 & 10.58\\
Biology & 18.10 & \cellcolor{BlueL}33.62 & 35.88 & 37.26 & \textbf{37.71} & 35.77\\
Earth Science & 28.08 & \cellcolor{BlueL}44.66 & 51.18 & \textbf{51.36} & 51.10 & 50.52\\
Economics & 16.45 & \cellcolor{BlueL}29.04 & 27.83 & \textbf{29.76} & 29.44 & 28.94\\
LeetCode & 24.71 & \cellcolor{BlueL}\textbf{32.81} & 24.38 & 31.43 & 31.88 & 26.18\\
Pony & 4.34 & \cellcolor{BlueL}17.29 & \textbf{18.94} & 18.56 & 14.42 & 14.04\\
Psychology & 13.42 & \cellcolor{BlueL}29.34 & 33.91 & \textbf{34.94} & 33.40 & 34.38\\
Robotics & 10.91 & \cellcolor{BlueL}26.41 & 30.88 & \textbf{31.07} & 28.41 & 27.89\\
StackOverflow & 16.18 & \cellcolor{BlueL}\textbf{28.04} & 27.79 & 27.87 & 27.05 & 27.46\\
Sust. Living & 16.13 & \cellcolor{BlueL}30.90 & 30.75 & 31.34 & 31.83 & \textbf{33.05}\\
TheoremQA-Q & 7.33 & \cellcolor{BlueL}\textbf{15.44} & 13.58 & 13.58 & 14.74 & 12.24\\
TheoremQA-T & 2.14 & \cellcolor{BlueL}10.73 & 11.90 & 11.60 & 11.94 & \textbf{12.56}\\
\bottomrule
\end{tabularx}
\end{minipage}
\par\vspace{12pt}
\begin{minipage}[t]{0.49\textwidth}
\vspace{0pt}\centering
\fontsize{9}{11}\selectfont
\textbf{(c) BGE candidates: Pointwise}\par\vspace{4pt}
\fontsize{8.5}{10.1}\selectfont
\setlength{\tabcolsep}{2pt}
\renewcommand{\arraystretch}{1.0}
\rowcolors{2}{TableStripe}{white}
\begin{tabularx}{\linewidth}{@{}>{\raggedright\arraybackslash}Xrrrrrr@{}}
\toprule
\rowcolor{LemonL}
Dataset & Initial & Jev & \multicolumn{2}{c}{GPT-5.6} & \multicolumn{2}{c}{Gemini}\\
\rowcolor{LemonL}
 & & 1.13 & Luna & Terra & \shortstack{3.5\\Flash} & \shortstack{3\\Pro}\\
\midrule
DL19 & 72.32 & \cellcolor{BlueL}71.81 & 74.35 & 74.52 & \textbf{75.38} & 74.34\\
DL20 & 70.22 & \cellcolor{BlueL}76.24 & 74.72 & 75.81 & \textbf{78.00} & 76.23\\
\addlinespace[1.5pt]\FamilyBreak\addlinespace[1.5pt]
ArguAna & 64.03 & \cellcolor{BlueL}61.66 & 61.21 & 61.57 & 64.86 & \textbf{66.16}\\
Climate-FEVER & 31.19 & \cellcolor{BlueL}24.66 & 24.74 & \textbf{26.91} & 25.41 & 25.74\\
DBPedia & 40.66 & \cellcolor{BlueL}47.82 & 48.95 & 50.26 & \textbf{50.43} & 46.61\\
FiQA & 40.55 & \cellcolor{BlueL}50.78 & 49.68 & 54.42 & \textbf{55.84} & 51.49\\
NFCorpus & 37.44 & \cellcolor{BlueL}41.95 & 42.17 & 42.78 & \textbf{43.28} & 41.89\\
SCIDOCS & 21.72 & \cellcolor{BlueL}22.65 & 22.86 & \textbf{24.85} & 24.71 & 22.59\\
SciFact & 74.04 & \cellcolor{BlueL}81.15 & 78.53 & 82.37 & \textbf{83.19} & 78.05\\
Touche-2020 & 25.71 & \cellcolor{BlueL}\textbf{31.81} & 26.78 & 31.37 & 31.42 & 27.53\\
TREC-COVID & 78.07 & \cellcolor{BlueL}\textbf{88.28} & 84.10 & 84.01 & 86.87 & 83.36\\
\addlinespace[1.5pt]\FamilyBreak\addlinespace[1.5pt]
AoPS & 5.60 & \cellcolor{BlueL}6.64 & 5.28 & \textbf{8.18} & 6.68 & 5.56\\
Biology & 14.60 & \cellcolor{BlueL}\textbf{35.30} & 27.42 & 27.28 & 29.88 & 28.52\\
Earth Science & 24.15 & \cellcolor{BlueL}\textbf{41.45} & 36.91 & 36.31 & 38.86 & 37.67\\
Economics & 14.09 & \cellcolor{BlueL}\textbf{33.43} & 22.94 & 24.06 & 26.36 & 26.75\\
LeetCode & 24.64 & \cellcolor{BlueL}23.75 & 19.82 & 28.07 & 25.41 & \textbf{29.04}\\
Pony & 8.90 & \cellcolor{BlueL}\textbf{36.00} & 33.91 & 28.55 & 25.68 & 21.39\\
Psychology & 15.16 & \cellcolor{BlueL}\textbf{35.74} & 30.45 & 29.58 & 31.10 & 31.18\\
Robotics & 12.08 & \cellcolor{BlueL}\textbf{27.74} & 21.48 & 25.93 & 25.88 & 24.38\\
StackOverflow & 12.09 & \cellcolor{BlueL}\textbf{30.87} & 24.02 & 25.57 & 25.62 & 27.93\\
Sust. Living & 14.68 & \cellcolor{BlueL}\textbf{35.16} & 23.95 & 23.81 & 30.05 & 28.60\\
TheoremQA-Q & 15.30 & \cellcolor{BlueL}24.17 & 21.71 & \textbf{24.75} & 22.75 & 22.11\\
TheoremQA-T & 6.13 & \cellcolor{BlueL}\textbf{20.75} & 18.18 & 19.07 & 18.68 & 15.60\\
\bottomrule
\end{tabularx}
\end{minipage}
\hfill
\begin{minipage}[t]{0.49\textwidth}
\vspace{0pt}\centering
\fontsize{9}{11}\selectfont
\textbf{(d) BGE candidates: Listwise}\par\vspace{4pt}
\fontsize{8.5}{10.1}\selectfont
\setlength{\tabcolsep}{2pt}
\renewcommand{\arraystretch}{1.0}
\rowcolors{2}{TableStripe}{white}
\begin{tabularx}{\linewidth}{@{}>{\raggedright\arraybackslash}Xrrrrrr@{}}
\toprule
\rowcolor{PinkL}
Dataset & Initial & Jev & \multicolumn{2}{c}{GPT-5.6} & \multicolumn{2}{c}{Gemini}\\
\rowcolor{PinkL}
 & & 1.13 & Luna & Terra & \shortstack{3.5\\Flash} & \shortstack{3\\Pro}\\
\midrule
DL19 & 72.32 & \cellcolor{BlueL}71.77 & 74.49 & \textbf{75.23} & 74.91 & 74.57\\
DL20 & 70.22 & \cellcolor{BlueL}72.54 & 75.96 & 76.61 & \textbf{78.11} & 77.06\\
\addlinespace[1.5pt]\FamilyBreak\addlinespace[1.5pt]
ArguAna & 64.03 & \cellcolor{BlueL}48.33 & 27.04 & 37.60 & \textbf{52.01} & 41.74\\
Climate-FEVER & 31.19 & \cellcolor{BlueL}\textbf{26.14} & 25.03 & 25.68 & 24.59 & 24.32\\
DBPedia & 40.66 & \cellcolor{BlueL}45.92 & 51.80 & 51.42 & \textbf{52.28} & 50.07\\
FiQA & 40.55 & \cellcolor{BlueL}51.17 & 50.76 & \textbf{55.30} & 52.89 & 53.64\\
NFCorpus & 37.44 & \cellcolor{BlueL}41.14 & 42.90 & 43.74 & \textbf{44.33} & 43.16\\
SCIDOCS & 21.72 & \cellcolor{BlueL}23.54 & 23.83 & 24.03 & \textbf{24.72} & 23.60\\
SciFact & 74.04 & \cellcolor{BlueL}81.80 & 81.66 & \textbf{82.47} & 81.43 & 80.74\\
Touche-2020 & 25.71 & \cellcolor{BlueL}28.17 & 30.05 & 33.24 & \textbf{33.82} & 32.38\\
TREC-COVID & 78.07 & \cellcolor{BlueL}84.12 & 85.12 & 86.76 & \textbf{89.09} & 86.42\\
\addlinespace[1.5pt]\FamilyBreak\addlinespace[1.5pt]
AoPS & 5.60 & \cellcolor{BlueL}\textbf{12.42} & 8.92 & 9.78 & 11.03 & 9.69\\
Biology & 14.60 & \cellcolor{BlueL}34.37 & 36.72 & 37.17 & 37.38 & \textbf{37.47}\\
Earth Science & 24.15 & \cellcolor{BlueL}39.31 & \textbf{44.27} & 43.68 & 43.25 & 42.50\\
Economics & 14.09 & \cellcolor{BlueL}33.97 & 33.04 & 35.82 & 10.59 & \textbf{36.09}\\
LeetCode & 24.64 & \cellcolor{BlueL}\textbf{27.77} & 23.26 & 26.73 & 27.11 & 24.42\\
Pony & 8.90 & \cellcolor{BlueL}27.12 & 27.50 & \textbf{29.34} & 24.97 & 26.24\\
Psychology & 15.16 & \cellcolor{BlueL}35.65 & 37.74 & \textbf{40.27} & 39.44 & 38.01\\
Robotics & 12.08 & \cellcolor{BlueL}29.46 & 30.51 & \textbf{33.17} & 30.35 & 28.38\\
StackOverflow & 12.09 & \cellcolor{BlueL}30.07 & 32.44 & \textbf{33.86} & 29.41 & 31.23\\
Sust. Living & 14.68 & \cellcolor{BlueL}32.97 & 34.11 & \textbf{38.22} & 36.67 & 36.61\\
TheoremQA-Q & 15.30 & \cellcolor{BlueL}\textbf{26.83} & 22.60 & 25.08 & 25.98 & 22.39\\
TheoremQA-T & 6.13 & \cellcolor{BlueL}18.36 & 17.70 & 18.78 & 19.16 & \textbf{19.18}\\
\bottomrule
\end{tabularx}
\end{minipage}
\caption{\textbf{Per-dataset reranking results.} nDCG@10 ($\times100$) over every original query. Panels compare pointwise and listwise ranking with BM25 and BGE candidates. Initial denotes the corresponding first-stage order, and bold marks the strongest reranked value in each row. Query counts appear in \Autoref{tab:coverage}. Sust. Living denotes Sustainable Living.}
\label{tab:per-dataset-results}
\label{tab:per_dataset_bm25_pw}
\label{tab:per_dataset_bm25_lw}
\label{tab:per_dataset_bge_pw}
\label{tab:per_dataset_bge_lw}
\end{table*}

% Generated by scripts/build_dataset_cost_table.py.
\begin{table*}[p]
\centering
\begin{minipage}[t]{0.488\textwidth}
\vspace{0pt}\centering
\fontsize{9}{11}\selectfont
\textbf{(a) BM25 candidates: Pointwise}\par\vspace{4pt}
\fontsize{8.5}{9.5}\selectfont
\setlength{\tabcolsep}{1.2pt}
\renewcommand{\arraystretch}{1.0}
\rowcolors{2}{TableStripe}{white}
\begin{tabularx}{\linewidth}{@{}>{\raggedright\arraybackslash}Xrrrrr@{}}
\toprule
\rowcolor{LemonL}
Dataset & \shortstack{Jev\\1.13} & \shortstack{GPT-5.6\\Luna} & \shortstack{GPT-5.6\\Terra} & \shortstack{Gemini 3.5\\Flash} & \shortstack{Gemini 3\\Pro}\\
\midrule
DL19 & \cellcolor{BlueL}0.03 & 0.31 & 3.10 & 2.01 & 5.75\\
DL20 & \cellcolor{BlueL}0.03 & 0.39 & 3.93 & 2.56 & 7.31\\
\FamilyBreak
ArguAna & \cellcolor{BlueL}3.82 & 24.21 & 242.22 & 176.28 & 332.81\\
Climate-FEVER & \cellcolor{BlueL}2.63 & 19.10 & 191.19 & 136.70 & 282.41\\
DBPedia & \cellcolor{BlueL}0.26 & 2.94 & 29.53 & 19.79 & 53.32\\
FiQA & \cellcolor{BlueL}1.20 & 8.46 & 84.63 & 61.34 & 124.80\\
NFCorpus & \cellcolor{BlueL}0.38 & 2.81 & 28.11 & 19.79 & 41.65\\
SCIDOCS & \cellcolor{BlueL}1.40 & 11.11 & 111.16 & 76.90 & 174.29\\
SciFact & \cellcolor{BlueL}0.52 & 3.92 & 39.19 & 27.26 & 57.22\\
Touche-2020 & \cellcolor{BlueL}0.18 & 1.06 & 10.59 & 7.90 & 13.92\\
TREC-COVID & \cellcolor{BlueL}0.08 & 0.62 & 6.23 & 4.44 & 9.59\\
\FamilyBreak
AoPS & \cellcolor{BlueL}0.32 & 1.99 & 20.04 & 14.45 & 27.19\\
Biology & \cellcolor{BlueL}0.14 & 1.11 & 11.12 & 7.75 & 17.16\\
Earth Science & \cellcolor{BlueL}0.31 & 2.25 & 22.50 & 16.80 & 30.43\\
Economics & \cellcolor{BlueL}0.32 & 1.96 & 19.66 & 14.72 & 27.21\\
LeetCode & \cellcolor{BlueL}0.71 & 3.95 & 39.72 & 30.58 & 51.25\\
Pony & \cellcolor{BlueL}0.15 & 1.18 & 11.81 & 8.70 & 19.44\\
Psychology & \cellcolor{BlueL}0.25 & 1.63 & 16.30 & 12.08 & 22.77\\
Robotics & \cellcolor{BlueL}0.41 & 2.36 & 23.60 & 19.53 & 33.65\\
StackOverflow & \cellcolor{BlueL}0.64 & 3.51 & 35.19 & 28.71 & 47.09\\
Sust. Living & \cellcolor{BlueL}0.21 & 1.45 & 14.54 & 10.79 & 21.25\\
TheoremQA-Q & \cellcolor{BlueL}0.44 & 2.88 & 28.92 & 21.55 & 43.42\\
TheoremQA-T & \cellcolor{BlueL}0.22 & 1.35 & 13.62 & 9.95 & 18.90\\
\midrule
\textbf{Total} & \textbf{14.65} & \textbf{100.53} & \textbf{1006.90} & \textbf{730.56} & \textbf{1462.84}\\
\bottomrule
\end{tabularx}
\end{minipage}\hfill
\begin{minipage}[t]{0.488\textwidth}
\vspace{0pt}\centering
\fontsize{9}{11}\selectfont
\textbf{(b) BM25 candidates: Listwise}\par\vspace{4pt}
\fontsize{8.5}{9.5}\selectfont
\setlength{\tabcolsep}{1.2pt}
\renewcommand{\arraystretch}{1.0}
\rowcolors{2}{TableStripe}{white}
\begin{tabularx}{\linewidth}{@{}>{\raggedright\arraybackslash}Xrrrrr@{}}
\toprule
\rowcolor{PinkL}
Dataset & \shortstack{Jev\\1.13} & \shortstack{GPT-5.6\\Luna} & \shortstack{GPT-5.6\\Terra} & \shortstack{Gemini 3.5\\Flash} & \shortstack{Gemini 3\\Pro}\\
\midrule
DL19 & \cellcolor{BlueL}0.03 & 0.20 & 1.97 & 1.40 & 2.25\\
DL20 & \cellcolor{BlueL}0.04 & 0.25 & 2.51 & 1.80 & 2.89\\
\FamilyBreak
ArguAna & \cellcolor{BlueL}3.61 & 19.37 & 192.07 & 142.45 & 205.91\\
Climate-FEVER & \cellcolor{BlueL}3.83 & 20.67 & 206.12 & 152.99 & 221.50\\
DBPedia & \cellcolor{BlueL}0.33 & 1.95 & 19.48 & 14.24 & 22.62\\
FiQA & \cellcolor{BlueL}1.72 & 9.51 & 95.13 & 72.99 & 104.46\\
NFCorpus & \cellcolor{BlueL}0.62 & 3.22 & 32.16 & 23.83 & 33.77\\
SCIDOCS & \cellcolor{BlueL}2.00 & 11.04 & 110.11 & 80.74 & 118.32\\
SciFact & \cellcolor{BlueL}0.83 & 4.31 & 43.25 & 31.31 & 44.61\\
Touche-2020 & \cellcolor{BlueL}0.18 & 1.51 & 15.11 & 11.45 & 16.20\\
TREC-COVID & \cellcolor{BlueL}0.13 & 0.71 & 7.05 & 5.29 & 7.58\\
\FamilyBreak
AoPS & \cellcolor{BlueL}0.44 & 2.20 & 21.91 & 16.86 & 23.89\\
Biology & \cellcolor{BlueL}0.12 & 0.80 & 8.06 & 5.85 & 8.94\\
Earth Science & \cellcolor{BlueL}0.22 & 2.94 & 30.48 & 21.95 & 34.16\\
Economics & \cellcolor{BlueL}0.35 & 2.02 & 20.45 & 15.42 & 22.45\\
LeetCode & \cellcolor{BlueL}0.69 & 3.83 & 38.39 & 30.79 & 43.28\\
Pony & \cellcolor{BlueL}0.16 & 0.88 & 8.94 & 6.97 & 10.23\\
Psychology & \cellcolor{BlueL}0.25 & 1.63 & 16.38 & 12.52 & 18.25\\
Robotics & \cellcolor{BlueL}0.27 & 1.56 & 16.09 & 13.24 & 19.28\\
StackOverflow & \cellcolor{BlueL}0.62 & 4.02 & 40.22 & 33.36 & 46.34\\
Sust. Living & \cellcolor{BlueL}0.20 & 1.24 & 12.52 & 9.74 & 13.28\\
TheoremQA-Q & \cellcolor{BlueL}0.60 & 3.03 & 30.34 & 24.27 & 34.22\\
TheoremQA-T & \cellcolor{BlueL}0.29 & 1.62 & 16.03 & 12.04 & 17.39\\
\midrule
\textbf{Total} & \textbf{17.54} & \textbf{98.50} & \textbf{984.77} & \textbf{741.51} & \textbf{1071.83}\\
\bottomrule
\end{tabularx}
\end{minipage}
\par\vspace{12pt}
\begin{minipage}[t]{0.488\textwidth}
\vspace{0pt}\centering
\fontsize{9}{11}\selectfont
\textbf{(c) BGE candidates: Pointwise}\par\vspace{4pt}
\fontsize{8.5}{9.5}\selectfont
\setlength{\tabcolsep}{1.2pt}
\renewcommand{\arraystretch}{1.0}
\rowcolors{2}{TableStripe}{white}
\begin{tabularx}{\linewidth}{@{}>{\raggedright\arraybackslash}Xrrrrr@{}}
\toprule
\rowcolor{LemonL}
Dataset & \shortstack{Jev\\1.13} & \shortstack{GPT-5.6\\Luna} & \shortstack{GPT-5.6\\Terra} & \shortstack{Gemini 3.5\\Flash} & \shortstack{Gemini 3\\Pro}\\
\midrule
DL19 & \cellcolor{BlueL}0.03 & 0.31 & 3.10 & 2.05 & 5.78\\
DL20 & \cellcolor{BlueL}0.03 & 0.39 & 3.91 & 2.60 & 7.33\\
\FamilyBreak
ArguAna & \cellcolor{BlueL}2.94 & 20.02 & 200.19 & 144.42 & 288.78\\
Climate-FEVER & \cellcolor{BlueL}2.40 & 17.97 & 179.71 & 127.60 & 271.84\\
DBPedia & \cellcolor{BlueL}0.25 & 2.92 & 29.29 & 19.62 & 53.12\\
FiQA & \cellcolor{BlueL}0.86 & 6.68 & 66.88 & 47.61 & 106.00\\
NFCorpus & \cellcolor{BlueL}0.57 & 4.18 & 41.84 & 29.79 & 61.89\\
SCIDOCS & \cellcolor{BlueL}1.24 & 10.30 & 102.99 & 71.35 & 166.68\\
SciFact & \cellcolor{BlueL}0.52 & 3.85 & 38.49 & 26.88 & 56.63\\
Touche-2020 & \cellcolor{BlueL}0.09 & 0.63 & 6.37 & 4.61 & 9.38\\
TREC-COVID & \cellcolor{BlueL}0.07 & 0.55 & 5.56 & 3.97 & 8.91\\
\FamilyBreak
AoPS & \cellcolor{BlueL}0.22 & 1.50 & 15.08 & 10.84 & 22.59\\
Biology & \cellcolor{BlueL}0.13 & 1.04 & 10.38 & 7.27 & 16.53\\
Earth Science & \cellcolor{BlueL}0.17 & 1.36 & 13.65 & 9.92 & 21.04\\
Economics & \cellcolor{BlueL}0.23 & 1.53 & 15.32 & 11.29 & 22.52\\
LeetCode & \cellcolor{BlueL}0.61 & 3.42 & 34.41 & 26.20 & 45.38\\
Pony & \cellcolor{BlueL}0.14 & 1.14 & 11.39 & 8.41 & 19.11\\
Psychology & \cellcolor{BlueL}0.19 & 1.35 & 13.54 & 10.06 & 20.22\\
Robotics & \cellcolor{BlueL}0.35 & 2.05 & 20.54 & 17.05 & 30.26\\
StackOverflow & \cellcolor{BlueL}0.48 & 2.74 & 27.45 & 22.27 & 38.42\\
Sust. Living & \cellcolor{BlueL}0.16 & 1.22 & 12.19 & 8.90 & 18.87\\
TheoremQA-Q & \cellcolor{BlueL}0.38 & 2.59 & 26.04 & 19.24 & 40.73\\
TheoremQA-T & \cellcolor{BlueL}0.18 & 1.15 & 11.51 & 8.31 & 16.87\\
\midrule
\textbf{Total} & \textbf{12.25} & \textbf{88.87} & \textbf{889.83} & \textbf{640.29} & \textbf{1348.88}\\
\bottomrule
\end{tabularx}
\end{minipage}\hfill
\begin{minipage}[t]{0.488\textwidth}
\vspace{0pt}\centering
\fontsize{9}{11}\selectfont
\textbf{(d) BGE candidates: Listwise}\par\vspace{4pt}
\fontsize{8.5}{9.5}\selectfont
\setlength{\tabcolsep}{1.2pt}
\renewcommand{\arraystretch}{1.0}
\rowcolors{2}{TableStripe}{white}
\begin{tabularx}{\linewidth}{@{}>{\raggedright\arraybackslash}Xrrrrr@{}}
\toprule
\rowcolor{PinkL}
Dataset & \shortstack{Jev\\1.13} & \shortstack{GPT-5.6\\Luna} & \shortstack{GPT-5.6\\Terra} & \shortstack{Gemini 3.5\\Flash} & \shortstack{Gemini 3\\Pro}\\
\midrule
DL19 & \cellcolor{BlueL}0.03 & 0.20 & 1.98 & 1.41 & 2.26\\
DL20 & \cellcolor{BlueL}0.04 & 0.25 & 2.48 & 1.78 & 2.86\\
\FamilyBreak
ArguAna & \cellcolor{BlueL}2.51 & 13.90 & 138.94 & 103.45 & 150.65\\
Climate-FEVER & \cellcolor{BlueL}3.51 & 18.86 & 188.26 & 139.56 & 204.25\\
DBPedia & \cellcolor{BlueL}0.32 & 1.91 & 19.13 & 13.93 & 22.24\\
FiQA & \cellcolor{BlueL}1.24 & 6.87 & 68.50 & 52.60 & 76.99\\
NFCorpus & \cellcolor{BlueL}0.94 & 4.81 & 48.10 & 35.89 & 50.79\\
SCIDOCS & \cellcolor{BlueL}1.82 & 9.97 & 99.63 & 73.17 & 107.57\\
SciFact & \cellcolor{BlueL}0.82 & 4.22 & 42.34 & 30.65 & 43.73\\
Touche-2020 & \cellcolor{BlueL}0.12 & 0.97 & 9.67 & 7.44 & 10.64\\
TREC-COVID & \cellcolor{BlueL}0.11 & 0.61 & 6.14 & 4.65 & 6.66\\
\FamilyBreak
AoPS & \cellcolor{BlueL}0.28 & 1.43 & 14.28 & 11.53 & 16.18\\
Biology & \cellcolor{BlueL}0.11 & 0.70 & 7.00 & 5.08 & 7.75\\
Earth Science & \cellcolor{BlueL}0.15 & 1.24 & 12.51 & 9.75 & 14.23\\
Economics & \cellcolor{BlueL}0.24 & 1.40 & 14.38 & 10.48 & 16.04\\
LeetCode & \cellcolor{BlueL}0.56 & 2.97 & 29.60 & 24.03 & 33.27\\
Pony & \cellcolor{BlueL}0.15 & 0.81 & 8.21 & 6.29 & 9.24\\
Psychology & \cellcolor{BlueL}0.18 & 1.29 & 12.98 & 10.14 & 14.47\\
Robotics & \cellcolor{BlueL}0.19 & 1.11 & 11.31 & 9.33 & 13.89\\
StackOverflow & \cellcolor{BlueL}0.44 & 2.73 & 27.52 & 22.27 & 32.75\\
Sust. Living & \cellcolor{BlueL}0.14 & 0.88 & 8.92 & 6.72 & 9.94\\
TheoremQA-Q & \cellcolor{BlueL}0.50 & 2.58 & 25.73 & 20.75 & 28.91\\
TheoremQA-T & \cellcolor{BlueL}0.23 & 1.22 & 12.22 & 9.17 & 13.28\\
\midrule
\textbf{Total} & \textbf{14.64} & \textbf{80.92} & \textbf{809.83} & \textbf{610.07} & \textbf{888.55}\\
\bottomrule
\end{tabularx}
\end{minipage}
\caption{\textbf{Per-dataset total reranking cost (USD).} Standardized single-pass costs cover every original query in each dataset at the recorded standard rates. Jev 1.13 values use reconstructed prompt-token counts. Totals use unrounded values. Sust. Living denotes Sustainable Living.}
\label{tab:dataset-total-cost}
\end{table*}

\FloatBarrier

\subsection{Neural and Open-Source Baselines}
\label{app:repository}
All eight neural and open-source configurations cover the 23 datasets under both candidate pools. \Autoref{tab:repository-datasets} and \Autoref{tab:repository-datasets-bm25} place their per-dataset results together, and \Autoref{tab:repository-groups} summarizes the BGE benchmark and overall means with intervals. Model-specific settings and ranking procedures are given in \Autoref{app:methods}.

These results complement the proprietary comparisons in the main text. Dedicated neural rerankers remain strong on conventional retrieval, with Qwen3-Reranker-4B particularly competitive on BEIR. On BRIGHT, Qwen3-8B and Qwen3.5-27B show that model scale and ranking formulation also affect the comparison with Jev. Qwen3.5-27B benefits from listwise ranking and approaches Jev's aggregate BRIGHT performance with BGE candidates.
\begin{table*}[htbp]
\centering
\footnotesize
\setlength{\tabcolsep}{2pt}
\renewcommand{\arraystretch}{1.0}
\rowcolors{2}{TableStripe}{white}
\begin{tabular}{lrrrrrrrr}
\toprule
\TableHeaderBlue
Dataset & \shortstack{BGE-reranker-\\v2-m3} & \multicolumn{2}{c}{Qwen3-Reranker} & \shortstack{RankZephyr\\7B} & \multicolumn{2}{c}{Qwen3-8B} & \multicolumn{2}{c}{Qwen3.5-27B}\\
\TableHeaderBlue
 & Pointwise & \shortstack{0.6B\\Pointwise} & \shortstack{4B\\Pointwise} & Listwise & Pointwise & Listwise & Pointwise & Listwise\\
\midrule
DL19 & 75.50 & 71.81 & \textbf{76.32} & 75.05 & 73.19 & 74.62 & 69.41 & 73.30\\
DL20 & 75.06 & 67.31 & 75.60 & \textbf{77.65} & 73.28 & 75.07 & 73.85 & 76.99\\
\addlinespace[3pt]\FamilyBreak\addlinespace[3pt]
ArguAna & 38.87 & 71.25 & \textbf{78.91} & 53.51 & 19.00 & 37.52 & 47.64 & 32.28\\
Climate-FEVER & 36.48 & 40.08 & \textbf{47.04} & 26.05 & 18.22 & 21.43 & 17.50 & 23.37\\
DBPedia & 47.50 & 46.01 & 50.96 & 48.72 & 43.43 & 48.42 & 41.12 & \textbf{51.38}\\
FiQA & 43.44 & 43.58 & 51.23 & 41.80 & 38.83 & 41.68 & 49.14 & \textbf{52.40}\\
NFCorpus & 34.10 & 38.86 & 41.62 & 39.26 & 38.88 & 39.15 & 40.54 & \textbf{43.21}\\
SCIDOCS & 18.35 & 21.72 & \textbf{25.98} & 21.81 & 18.19 & 20.15 & 20.58 & 23.20\\
SciFact & 73.31 & 77.28 & 79.10 & 76.07 & 71.26 & 74.97 & 78.36 & \textbf{81.66}\\
Touche-2020 & 34.40 & 30.44 & \textbf{39.55} & 26.27 & 28.15 & 28.29 & 23.05 & 29.55\\
TREC-COVID & 81.60 & 88.71 & \textbf{89.89} & 86.86 & 82.66 & 86.35 & 81.54 & 86.16\\
\addlinespace[3pt]\FamilyBreak\addlinespace[3pt]
AoPS & 4.31 & 8.52 & 7.58 & 5.48 & 1.85 & 4.57 & 3.96 & \textbf{9.58}\\
Biology & 12.39 & 17.65 & 25.32 & 20.89 & 27.20 & 27.11 & 31.85 & \textbf{34.21}\\
Earth Science & 22.44 & 23.78 & 32.70 & 18.12 & 31.93 & 31.06 & 35.59 & \textbf{41.22}\\
Economics & 8.11 & 15.01 & 19.44 & 17.62 & 24.18 & 22.22 & 30.38 & \textbf{33.51}\\
LeetCode & 18.68 & 26.51 & \textbf{30.24} & 24.64 & 19.36 & 23.94 & 21.92 & 29.18\\
Pony & 5.43 & 3.57 & 14.45 & 26.62 & \textbf{29.04} & 14.56 & 22.90 & 20.38\\
Psychology & 11.67 & 18.05 & 26.21 & 17.12 & 27.76 & 30.35 & 34.86 & \textbf{36.65}\\
Robotics & 7.13 & 14.67 & 20.11 & 12.21 & 19.49 & 20.51 & 28.60 & \textbf{29.46}\\
StackOverflow & 6.82 & 14.27 & 23.45 & 9.17 & 21.05 & 19.24 & \textbf{28.60} & 26.90\\
Sustainable Living & 12.76 & 12.64 & 22.55 & 19.91 & 22.43 & 29.23 & 32.05 & \textbf{35.62}\\
TheoremQA-Q & 13.02 & 21.75 & 23.31 & 15.73 & 17.61 & 18.13 & 20.87 & \textbf{25.27}\\
TheoremQA-T & 5.44 & 16.53 & 17.96 & 9.08 & 18.63 & 17.38 & 19.06 & \textbf{19.52}\\
\bottomrule
\end{tabular}
\caption{\textbf{Per-dataset neural and open-source LLM results, BGE candidates.} nDCG@10 ($\times100$) over all original queries. All configurations use the evaluation procedure in \Autoref{app:implementation}.}
\label{tab:repository-datasets}
\end{table*}

\begin{table*}[tp]
\centering
\footnotesize
\setlength{\tabcolsep}{2pt}
\renewcommand{\arraystretch}{1.0}
\rowcolors{2}{TableStripe}{white}
\begin{tabular}{lrrrrrrrr}
\toprule
\TableHeaderBlue
Dataset & \shortstack{BGE-reranker-\\v2-m3} & \multicolumn{2}{c}{Qwen3-Reranker} & \shortstack{RankZephyr\\7B} & \multicolumn{2}{c}{Qwen3-8B} & \multicolumn{2}{c}{Qwen3.5-27B}\\
\TableHeaderBlue
 & Pointwise & \shortstack{0.6B\\Pointwise} & \shortstack{4B\\Pointwise} & Listwise & Pointwise & Listwise & Pointwise & Listwise\\
\midrule
DL19 & 73.29 & 70.36 & \textbf{74.40} & 73.49 & 65.24 & 71.86 & 68.23 & 73.14\\
DL20 & 68.70 & 63.98 & 69.66 & 69.78 & 61.47 & 68.22 & 67.68 & \textbf{71.59}\\
\addlinespace[3pt]\FamilyBreak\addlinespace[3pt]
ArguAna & 51.42 & 68.48 & \textbf{75.59} & 45.50 & 21.13 & 30.57 & 46.39 & 33.85\\
Climate-FEVER & 31.77 & 33.10 & \textbf{37.51} & 23.49 & 15.63 & 19.12 & 15.06 & 20.69\\
DBPedia & 44.42 & 42.67 & \textbf{46.41} & 43.92 & 35.65 & 40.90 & 34.34 & 45.86\\
FiQA & 39.50 & 39.73 & \textbf{44.65} & 36.19 & 31.75 & 35.54 & 42.54 & 43.74\\
NFCorpus & 33.63 & 36.43 & 37.62 & 35.37 & 35.05 & 35.85 & 35.56 & \textbf{37.82}\\
SCIDOCS & 16.99 & 20.21 & \textbf{23.13} & 19.01 & 16.25 & 18.02 & 18.49 & 20.90\\
SciFact & 73.12 & 76.57 & 78.76 & 75.02 & 71.62 & 71.82 & 77.83 & \textbf{80.19}\\
Touche-2020 & 37.39 & 32.98 & \textbf{41.60} & 31.82 & 33.61 & 33.57 & 24.18 & 34.13\\
TREC-COVID & 78.22 & \textbf{85.97} & 85.17 & 84.11 & 75.87 & 80.73 & 80.44 & 83.75\\
\addlinespace[3pt]\FamilyBreak\addlinespace[3pt]
AoPS & 5.91 & \textbf{10.90} & 10.40 & 7.57 & 5.57 & 5.68 & 5.57 & 9.96\\
Biology & 13.78 & 16.92 & 23.43 & 21.07 & 28.12 & 27.18 & 29.81 & \textbf{33.43}\\
Earth Science & 27.08 & 27.74 & 36.87 & 21.49 & 39.47 & 33.95 & 41.20 & \textbf{44.90}\\
Economics & 8.45 & 15.36 & 18.67 & 16.72 & 22.84 & 17.98 & 27.09 & \textbf{28.22}\\
LeetCode & 21.34 & 30.89 & 34.05 & 26.95 & 22.74 & 25.29 & 29.40 & \textbf{34.71}\\
Pony & 7.02 & 8.91 & 8.04 & \textbf{16.36} & 15.61 & 8.41 & 13.18 & 13.56\\
Psychology & 13.37 & 20.76 & 25.28 & 20.47 & 27.04 & 26.84 & 31.28 & \textbf{33.39}\\
Robotics & 8.54 & 16.54 & 22.65 & 12.75 & 18.39 & 21.19 & 25.47 & \textbf{29.33}\\
StackOverflow & 9.41 & 18.90 & 23.89 & 13.63 & 20.45 & 18.25 & \textbf{26.61} & 24.49\\
Sustainable Living & 13.25 & 13.62 & 22.93 & 19.01 & 23.71 & 24.38 & 30.66 & \textbf{32.55}\\
TheoremQA-Q & 8.40 & 12.40 & 12.94 & 10.05 & 11.97 & 9.95 & 11.96 & \textbf{14.94}\\
TheoremQA-T & 4.78 & 10.78 & 10.90 & 4.79 & 11.35 & 9.95 & 11.39 & \textbf{11.55}\\
\bottomrule
\end{tabular}
\caption{\textbf{Per-dataset neural and open-source LLM results, BM25 candidates.} nDCG@10 ($\times100$) over all original queries. All configurations use the evaluation procedure in \Autoref{app:implementation}.}
\label{tab:repository-datasets-bm25}
\end{table*}

\begin{table*}[htbp]
\centering
\fontsize{8.8}{10.3}\selectfont
\setlength{\tabcolsep}{2.5pt}
\renewcommand{\arraystretch}{1.0}
\rowcolors{2}{TableStripe}{white}
\begin{tabularx}{\textwidth}{@{}>{\raggedright\arraybackslash}Xcllll@{}}
\toprule
\TableHeaderBlue
Model & Mode & TREC DL & BEIR & BRIGHT & All\\
\midrule
BGE-reranker-v2-m3 & Pointwise & \ResultCI{75.28}{70.73}{79.57} & \ResultCI{45.34}{34.03}{58.27} & \ResultCI{10.68}{7.87}{13.95} & \ResultCI{29.86}{20.11}{40.36}\\
\addlinespace[3pt]
Qwen3-Reranker-0.6B & Pointwise & \ResultCI{69.56}{64.86}{74.08} & \ResultCI{50.88}{37.64}{65.27} & \ResultCI{16.08}{12.57}{19.50} & \ResultCI{34.35}{24.87}{44.50}\\
\addlinespace[3pt]
Qwen3-Reranker-4B & Pointwise & \ResultCI{75.96}{71.78}{79.92} & \ResultCI{56.03}{43.49}{69.45} & \ResultCI{21.94}{18.12}{25.51} & \ResultCI{39.98}{30.61}{50.19}\\
\addlinespace[3pt]
RankZephyr 7B & Listwise & \ResultCI{76.35}{72.14}{80.30} & \ResultCI{46.70}{33.65}{60.77} & \ResultCI{16.38}{12.89}{19.75} & \ResultCI{33.46}{24.09}{43.81}\\
\addlinespace[3pt]
Qwen3-8B & Pointwise & \ResultCI{73.23}{68.79}{77.52} & \ResultCI{39.85}{26.61}{54.84} & \ResultCI{21.71}{17.13}{25.53} & \ResultCI{33.29}{25.38}{41.97}\\
 & Listwise & \ResultCI{74.85}{70.43}{78.95} & \ResultCI{44.22}{31.18}{58.86} & \ResultCI{21.52}{17.31}{25.40} & \ResultCI{35.04}{26.80}{44.56}\\
\addlinespace[3pt]
Qwen3.5-27B & Pointwise & \ResultCI{71.63}{66.91}{76.18} & \ResultCI{44.39}{30.64}{59.39} & \ResultCI{25.89}{20.72}{30.30} & \ResultCI{37.10}{28.91}{45.82}\\
 & Listwise & \ResultCI{75.14}{70.32}{79.58} & \ResultCI{47.02}{33.61}{62.13} & \ResultCI{28.46}{23.47}{33.04} & \ResultCI{39.78}{31.92}{48.40}\\
\bottomrule
\end{tabularx}
\caption{\textbf{Neural and open-source aggregate results, BGE candidates.} Dataset-macro nDCG@10. TREC DL uses a stratified query bootstrap, and the other groups use a dataset bootstrap (\Autoref{app:significance}).}
\label{tab:repository-groups}
\end{table*}

\subsection{Task and Ranking Formulation}
\label{app:analysis}
\begin{figure*}[!b]
\centering
\begin{minipage}[t]{0.48\textwidth}
\centering
\includegraphics[width=\linewidth]{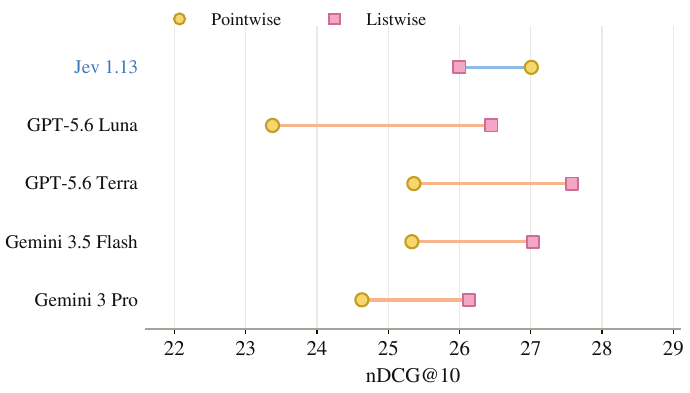}
\caption{\textbf{Pointwise and listwise BRIGHT nDCG@10 with BM25 candidates.}}
\label{fig:bright-bm25}
\end{minipage}\hfill
\begin{minipage}[t]{0.48\textwidth}
\centering
\includegraphics[width=\linewidth]{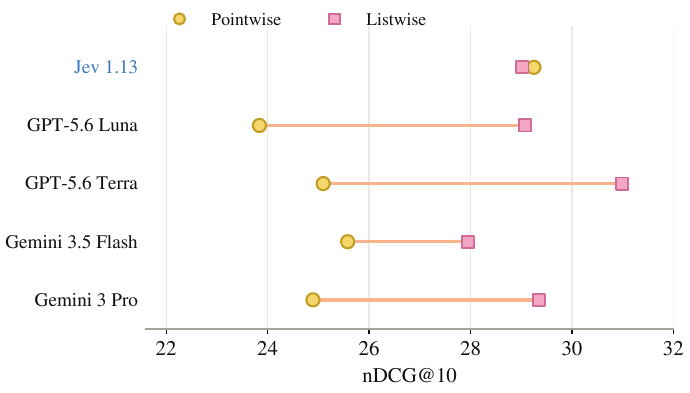}
\caption{\textbf{Pointwise and listwise BRIGHT nDCG@10 with BGE candidates.}}
\label{fig:bright-bge}
\end{minipage}
\end{figure*}

\Autoref{fig:bright-bm25} and \Autoref{fig:bright-bge} compare pointwise and listwise BRIGHT results within each model. The proprietary LLMs benefit from comparative context in both candidate pools, while Jev's two formulations remain close. \Autoref{tab:finding-domain} provides the values underlying the comparison across benchmark families, and \Autoref{tab:finding-formulation} reports paired formulation changes for all three benchmarks and the full suite.

The distinction between BRIGHT and conventional retrieval matters when choosing a formulation. Independent judgments already recover much of Jev's useful ranking signal on BRIGHT. For the proprietary LLMs, exposing alternative documents often changes which candidates receive priority. The mechanism results in \Autoref{app:mechanism-results} examine this behavior at the level of document support and local preferences.
\begin{table*}[htbp]
\centering
\small
\setlength{\tabcolsep}{4pt}
\renewcommand{\arraystretch}{1.16}
\rowcolors{2}{TableStripe}{white}
\begin{tabular}{lllrrl}
\toprule
\TableHeaderBlue
Pool & Benchmark & Comparator & Jev 1.13 & Comparator & $\Delta$ [95\% CI]\\
\midrule
BM25 & TREC DL & Gemini 3.5 Flash & 71.48 & 72.06 & \ResultCI{\textminus{}0.58}{\textminus{}2.45}{+1.20}\\
 & BEIR & GPT-5.6 Terra & 47.60 & 48.66 & \ResultCI{\textminus{}1.06}{\textminus{}2.14}{+0.01}\\
 & BRIGHT &  & 27.01 & 25.36 & \AheadJev{}\ResultCI{+1.65}{+0.42}{+2.50}\\
 & All &  & 38.93 & 38.31 & \ResultCI{+0.62}{\textminus{}0.34}{+1.34}\\
\addlinespace[5pt]
BGE & TREC DL & Gemini 3.5 Flash & 74.03 & 76.69 & \AheadLLM{}\ResultCI{\textminus{}2.66}{\textminus{}5.02}{\textminus{}0.58}\\
 & BEIR &  & 50.08 & 51.78 & \AheadLLM{}\ResultCI{\textminus{}1.69}{\textminus{}2.87}{\textminus{}0.48}\\
 & BRIGHT &  & 29.25 & 25.58 & \AheadJev{}\ResultCI{+3.67}{+1.41}{+5.35}\\
 & All &  & 41.30 & 40.28 & \ResultCI{+1.02}{\textminus{}0.47}{+2.56}\\
\bottomrule
\end{tabular}
\caption{\textbf{Pointwise relative advantage.} Jev 1.13 pointwise minus the strongest proprietary pointwise model in each benchmark group and candidate pool. The comparator is reselected in every bootstrap draw. TREC DL uses stratified query resampling and the other groups use dataset resampling (\Autoref{app:significance}). The three benchmark-family rows underlie \Autoref{fig:finding-domain}.}
\label{tab:finding-domain}
\end{table*}

\begin{table*}[htbp]
\centering
\fontsize{8.8}{10.3}\selectfont
\setlength{\tabcolsep}{2.5pt}
\renewcommand{\arraystretch}{1.0}
\rowcolors{2}{TableStripe}{white}
\begin{tabularx}{\textwidth}{@{}>{\raggedright\arraybackslash}Xlllll@{}}
\toprule
\TableHeaderBlue
Model & Pool & TREC DL & BEIR & BRIGHT & All\\
\midrule
\JevRow
Jev 1.13 & BM25 & \AheadPoint{}\ResultCI{\textminus{}6.01}{\textminus{}8.84}{\textminus{}3.22} & \AheadPoint{}\ResultCI{\textminus{}3.01}{\textminus{}6.16}{\textminus{}0.62} & \ResultCI{\textminus{}1.01}{\textminus{}2.38}{+0.26} & \AheadPoint{}\ResultCI{\textminus{}2.23}{\textminus{}3.76}{\textminus{}0.90}\\
\JevRow
 & BGE & \ResultCI{\textminus{}1.87}{\textminus{}4.44}{+0.85} & \ResultCI{\textminus{}2.27}{\textminus{}5.54}{+0.10} & \ResultCI{\textminus{}0.23}{\textminus{}2.31}{+1.73} & \ResultCI{\textminus{}1.17}{\textminus{}2.83}{+0.31}\\
\addlinespace[4pt]
GPT-5.6 Luna & BM25 & \AheadList{}\ResultCI{+3.19}{+1.24}{+5.14} & \ResultCI{\textminus{}2.33}{\textminus{}8.29}{+1.93} & \AheadList{}\ResultCI{+3.07}{+1.53}{+4.69} & \ResultCI{+0.97}{\textminus{}1.94}{+3.06}\\
 & BGE & \ResultCI{+0.69}{\textminus{}1.73}{+3.25} & \ResultCI{\textminus{}2.31}{\textminus{}10.51}{+2.22} & \AheadList{}\ResultCI{+5.23}{+2.23}{+7.80} & \ResultCI{+1.88}{\textminus{}2.18}{+4.81}\\
\addlinespace[4pt]
GPT-5.6 Terra & BM25 & \AheadList{}\ResultCI{+3.04}{+1.29}{+4.79} & \ResultCI{\textminus{}1.63}{\textminus{}5.83}{+1.29} & \AheadList{}\ResultCI{+2.22}{+0.48}{+3.88} & \ResultCI{+0.78}{\textminus{}1.37}{+2.45}\\
 & BGE & \ResultCI{+0.76}{\textminus{}1.49}{+2.94} & \ResultCI{\textminus{}2.03}{\textminus{}7.78}{+1.30} & \AheadList{}\ResultCI{+5.90}{+2.97}{+8.85} & \ResultCI{+2.35}{\textminus{}0.89}{+5.07}\\
\addlinespace[4pt]
Gemini 3.5 Flash & BM25 & \AheadList{}\ResultCI{+2.47}{+0.83}{+4.07} & \ResultCI{+0.29}{\textminus{}1.05}{+1.47} & \AheadList{}\ResultCI{+1.70}{+0.62}{+2.94} & \AheadList{}\ResultCI{+1.21}{+0.35}{+2.08}\\
 & BGE & \ResultCI{\textminus{}0.18}{\textminus{}2.29}{+1.75} & \ResultCI{\textminus{}1.20}{\textminus{}4.56}{+1.12} & \ResultCI{+2.37}{\textminus{}1.48}{+5.15} & \ResultCI{+0.75}{\textminus{}1.63}{+2.77}\\
\addlinespace[4pt]
Gemini 3 Pro & BM25 & \AheadList{}\ResultCI{+6.38}{+3.23}{+9.31} & \ResultCI{+0.59}{\textminus{}3.09}{+3.62} & \ResultCI{+1.50}{\textminus{}0.89}{+3.21} & \ResultCI{+1.57}{\textminus{}0.39}{+3.21}\\
 & BGE & \ResultCI{+0.53}{\textminus{}2.19}{+3.26} & \ResultCI{\textminus{}0.82}{\textminus{}7.14}{+3.00} & \AheadList{}\ResultCI{+4.46}{+2.21}{+6.42} & \ResultCI{+2.05}{\textminus{}0.91}{+4.21}\\
\bottomrule
\end{tabularx}
\caption{\textbf{Listwise minus pointwise nDCG@10.} Positive values favor listwise ranking. TREC DL uses a stratified query bootstrap, and the other groups use a dataset bootstrap (\Autoref{app:significance}).}
\label{tab:finding-formulation}
\end{table*}

\subsection{Additional Evaluation Metrics}
\label{app:additional-metrics}
\Autoref{tab:additional-metrics} reports MRR@10, Recall@10, and Recall@100 alongside nDCG@10. MRR@10 describes how early the first relevant document appears, while Recall@10 measures the relevant documents retained near the top. Recall@100 reflects the coverage of the evaluated ranking. These complementary views help distinguish placing an answer early from returning a broader set of relevant documents.

Jev's supplementary metrics are imported from earlier aggregate summaries. Its Recall@100 values have not been recomputed against the common candidate pools, so they retain the scope of those archived runs. The matched-pool ranking comparisons use the query-level nDCG@10 results described in \Autoref{app:repro}.
\begin{table*}[htbp]
\centering
\fontsize{8.5}{10.3}\selectfont
\setlength{\tabcolsep}{3pt}
\renewcommand{\arraystretch}{1.05}
\rowcolors{2}{TableStripe}{white}
\begin{tabularx}{\textwidth}{@{}>{\raggedright\arraybackslash}Xcrrrrrrrr@{}}
\toprule
\TableHeaderBlue
Model & Mode & \multicolumn{4}{c}{BM25 candidates} & \multicolumn{4}{c}{BGE candidates}\\
\cmidrule(lr){3-6}\cmidrule(l){7-10}
\TableHeaderBlue
 & & nDCG@10 & MRR@10 & Recall@10 & Recall@100 & nDCG@10 & MRR@10 & Recall@10 & Recall@100\\
\midrule
Initial retrieval & Initial & 25.80 & 35.87 & 21.72 & 42.14 & 31.45 & 40.50 & 25.17 & 48.95\\
\addlinespace[2pt]
\JevRow
Jev 1.13 & Pointwise & 38.93 & 49.80 & 32.39 & 42.65 & 41.30 & 52.00 & 34.70 & 49.93\\
\JevRow
 & Listwise & 36.70 & 49.63 & 30.57 & 42.65 & 40.13 & 52.22 & 34.11 & 49.93\\
\addlinespace[2pt]
GPT-5.6 Luna & Pointwise & 36.73 & 47.77 & 29.74 & 42.10 & 38.01 & 47.45 & 31.84 & 48.95\\
 & Listwise & 37.70 & 48.74 & 29.43 & 41.95 & 39.89 & 50.05 & 31.83 & 48.85\\
\addlinespace[2pt]
GPT-5.6 Terra & Pointwise & 38.31 & 49.79 & 31.16 & 42.10 & 39.57 & 49.45 & 33.00 & 48.95\\
 & Listwise & 39.10 & 50.20 & 30.91 & 41.95 & 41.91 & 52.46 & 33.57 & 48.80\\
\addlinespace[2pt]
Gemini 3.5 Flash & Pointwise & 38.30 & 50.26 & 30.54 & 42.10 & 40.28 & 50.47 & 32.84 & 48.95\\
 & Listwise & 39.51 & 50.27 & 31.57 & 41.81 & 41.02 & 50.78 & 33.05 & 46.74\\
\addlinespace[2pt]
Gemini 3 Pro & Pointwise & 36.28 & 47.73 & 30.08 & 42.10 & 38.81 & 48.69 & 32.42 & 48.95\\
 & Listwise & 37.85 & 48.89 & 30.32 & 41.42 & 40.87 & 51.19 & 33.02 & 48.60\\
\bottomrule
\end{tabularx}
\caption{\textbf{Additional evaluation metrics.} Dataset-macro means on the 0--100 scale. Initial retrieval uses BM25 in the left block and BGE-base-en-v1.5 in the right block. Jev 1.13's supplementary values are archive-reported aggregates. Its Recall@100 has not been recomputed for the common candidate pools. See \Autoref{app:additional-metrics}.}
\label{tab:additional-metrics}
\end{table*}

\subsection{Paired Model Comparisons}
\label{app:paired-results}
The following tables report paired nDCG@10 differences using the bootstrap procedures in \Autoref{app:significance}. Each comparison aligns the datasets and includes every original query. \Autoref{tab:paired-primary-bm25} and \Autoref{tab:paired-primary-bge} place TREC DL, BEIR, BRIGHT, and All side by side for each candidate pool. \Autoref{tab:paired-neural-open} compares Jev with the neural and open-source baselines across the same groups using BGE candidates.

Paired intervals make the task dependence of the results easier to inspect. They show how consistent a model's average advantage is across the resampled queries or datasets and distinguish the pointwise comparisons from the improvements obtained with listwise context. The color of a highlighted interval identifies the model or formulation ahead.
  \begin{table*}[p]
  \centering
  \begin{minipage}{\textwidth}
  \setlength{\parskip}{0pt}%
  \captionsetup{position=bottom,skip=3pt}%
  \renewenvironment{table*}[1][]{%
    \par\begingroup\captionsetup{type=table}%
  }{\par\endgroup}%
  \begin{table*}[htbp]
\centering
\PaperPairedTableFont
\setlength{\tabcolsep}{1.5pt}
\renewcommand{\arraystretch}{1.0}
\rowcolors{2}{TableStripe}{white}
\begin{tabularx}{\textwidth}{@{}>{\raggedright\arraybackslash}Xccllll@{}}
\toprule
\TableHeaderBlue
Model & Mode & \shortstack{Reference\\mode} & TREC DL & BEIR & BRIGHT & All\\
\midrule
GPT-5.6 Luna & \PaperModeP{} & \PaperModeP{} & \ResultCI{\textminus{}1.92}{\textminus{}4.27}{+0.30} & \ResultCI{\textminus{}0.36}{\textminus{}1.45}{+1.07} & \AheadJev{}\ResultCI{\textminus{}3.63}{\textminus{}5.38}{\textminus{}2.24} & \AheadJev{}\ResultCI{\textminus{}2.20}{\textminus{}3.37}{\textminus{}1.08}\\
 & \PaperModeP{} & \PaperModeL{} & \AheadLLM{}\ResultCI{+4.09}{+1.29}{+6.89} & \ResultCI{+2.66}{\textminus{}0.02}{+5.70} & \AheadJev{}\ResultCI{\textminus{}2.62}{\textminus{}4.61}{\textminus{}0.57} & \ResultCI{+0.03}{\textminus{}1.91}{+2.01}\\
 & \PaperModeL{} & \PaperModeP{} & \ResultCI{+1.26}{\textminus{}0.68}{+3.17} & \ResultCI{\textminus{}2.68}{\textminus{}8.99}{+1.20} & \ResultCI{\textminus{}0.56}{\textminus{}2.68}{+1.17} & \ResultCI{\textminus{}1.23}{\textminus{}4.04}{+0.78}\\
 & \PaperModeL{} & \PaperModeL{} & \AheadLLM{}\ResultCI{+7.27}{+4.70}{+9.90} & \ResultCI{+0.33}{\textminus{}3.73}{+3.21} & \ResultCI{+0.45}{\textminus{}1.82}{+2.53} & \ResultCI{+1.00}{\textminus{}1.03}{+2.77}\\
 & \PaperModeL{} & \PaperModeP{}\textsuperscript{$\dagger$} & \AheadList{}\ResultCI{+3.19}{+1.24}{+5.14} & \ResultCI{\textminus{}2.33}{\textminus{}8.29}{+1.93} & \AheadList{}\ResultCI{+3.07}{+1.53}{+4.69} & \ResultCI{+0.97}{\textminus{}1.94}{+3.06}\\
\addlinespace[2pt]
GPT-5.6 Terra & \PaperModeP{} & \PaperModeP{} & \ResultCI{\textminus{}2.02}{\textminus{}4.16}{+0.02} & \ResultCI{+1.06}{\textminus{}0.03}{+2.16} & \AheadJev{}\ResultCI{\textminus{}1.65}{\textminus{}3.04}{\textminus{}0.48} & \ResultCI{\textminus{}0.62}{\textminus{}1.61}{+0.32}\\
 & \PaperModeP{} & \PaperModeL{} & \AheadLLM{}\ResultCI{+3.99}{+1.21}{+6.89} & \AheadLLM{}\ResultCI{+4.08}{+1.93}{+6.56} & \ResultCI{\textminus{}0.64}{\textminus{}2.04}{+0.60} & \AheadLLM{}\ResultCI{+1.61}{+0.16}{+3.15}\\
 & \PaperModeL{} & \PaperModeP{} & \ResultCI{+1.02}{\textminus{}0.70}{+2.77} & \ResultCI{\textminus{}0.57}{\textminus{}5.44}{+2.46} & \ResultCI{+0.57}{\textminus{}0.69}{+1.87} & \ResultCI{+0.16}{\textminus{}1.89}{+1.67}\\
 & \PaperModeL{} & \PaperModeL{} & \AheadLLM{}\ResultCI{+7.03}{+4.26}{+9.84} & \AheadLLM{}\ResultCI{+2.45}{+0.12}{+4.29} & \AheadLLM{}\ResultCI{+1.58}{+0.10}{+3.26} & \AheadLLM{}\ResultCI{+2.39}{+1.05}{+3.68}\\
 & \PaperModeL{} & \PaperModeP{}\textsuperscript{$\dagger$} & \AheadList{}\ResultCI{+3.04}{+1.29}{+4.79} & \ResultCI{\textminus{}1.63}{\textminus{}5.83}{+1.29} & \AheadList{}\ResultCI{+2.22}{+0.48}{+3.88} & \ResultCI{+0.78}{\textminus{}1.37}{+2.45}\\
\addlinespace[2pt]
Gemini 3.5 Flash & \PaperModeP{} & \PaperModeP{} & \ResultCI{+0.58}{\textminus{}1.21}{+2.45} & \ResultCI{+0.48}{\textminus{}0.66}{+1.59} & \AheadJev{}\ResultCI{\textminus{}1.68}{\textminus{}2.83}{\textminus{}0.70} & \ResultCI{\textminus{}0.63}{\textminus{}1.50}{+0.18}\\
 & \PaperModeP{} & \PaperModeL{} & \AheadLLM{}\ResultCI{+6.58}{+4.29}{+9.01} & \AheadLLM{}\ResultCI{+3.50}{+1.33}{+5.86} & \ResultCI{\textminus{}0.67}{\textminus{}1.81}{+0.44} & \AheadLLM{}\ResultCI{+1.59}{+0.18}{+3.11}\\
 & \PaperModeL{} & \PaperModeP{} & \AheadLLM{}\ResultCI{+3.05}{+1.39}{+4.71} & \ResultCI{+0.78}{\textminus{}1.21}{+2.22} & \ResultCI{+0.02}{\textminus{}1.56}{+1.33} & \ResultCI{+0.58}{\textminus{}0.61}{+1.59}\\
 & \PaperModeL{} & \PaperModeL{} & \AheadLLM{}\ResultCI{+9.06}{+6.52}{+11.63} & \AheadLLM{}\ResultCI{+3.79}{+2.14}{+5.42} & \ResultCI{+1.03}{\textminus{}0.35}{+2.53} & \AheadLLM{}\ResultCI{+2.81}{+1.45}{+4.25}\\
 & \PaperModeL{} & \PaperModeP{}\textsuperscript{$\dagger$} & \AheadList{}\ResultCI{+2.47}{+0.83}{+4.07} & \ResultCI{+0.29}{\textminus{}1.05}{+1.47} & \AheadList{}\ResultCI{+1.70}{+0.62}{+2.94} & \AheadList{}\ResultCI{+1.21}{+0.35}{+2.08}\\
\addlinespace[2pt]
Gemini 3 Pro & \PaperModeP{} & \PaperModeP{} & \AheadJev{}\ResultCI{\textminus{}5.84}{\textminus{}8.43}{\textminus{}3.37} & \ResultCI{\textminus{}2.32}{\textminus{}4.76}{+0.45} & \AheadJev{}\ResultCI{\textminus{}2.38}{\textminus{}3.84}{\textminus{}1.17} & \AheadJev{}\ResultCI{\textminus{}2.65}{\textminus{}3.92}{\textminus{}1.35}\\
 & \PaperModeP{} & \PaperModeL{} & \ResultCI{+0.16}{\textminus{}2.49}{+2.88} & \ResultCI{+0.70}{\textminus{}1.92}{+3.86} & \AheadJev{}\ResultCI{\textminus{}1.37}{\textminus{}2.59}{\textminus{}0.07} & \ResultCI{\textminus{}0.43}{\textminus{}1.69}{+1.07}\\
 & \PaperModeL{} & \PaperModeP{} & \ResultCI{+0.54}{\textminus{}2.25}{+3.01} & \ResultCI{\textminus{}1.72}{\textminus{}6.01}{+0.90} & \ResultCI{\textminus{}0.87}{\textminus{}2.85}{+0.74} & \ResultCI{\textminus{}1.08}{\textminus{}3.13}{+0.42}\\
 & \PaperModeL{} & \PaperModeL{} & \AheadLLM{}\ResultCI{+6.55}{+3.27}{+9.62} & \ResultCI{+1.29}{\textminus{}0.92}{+3.57} & \ResultCI{+0.13}{\textminus{}1.91}{+2.07} & \ResultCI{+1.14}{\textminus{}0.39}{+2.74}\\
 & \PaperModeL{} & \PaperModeP{}\textsuperscript{$\dagger$} & \AheadList{}\ResultCI{+6.38}{+3.23}{+9.31} & \ResultCI{+0.59}{\textminus{}3.09}{+3.62} & \ResultCI{+1.50}{\textminus{}0.89}{+3.21} & \ResultCI{+1.57}{\textminus{}0.39}{+3.21}\\
\addlinespace[2pt]
Jev 1.13 & \PaperModeP{} & Initial & \AheadJev{}\ResultCI{+22.24}{+17.75}{+26.78} & \AheadJev{}\ResultCI{+10.86}{+5.54}{+16.21} & \AheadJev{}\ResultCI{+13.32}{+10.53}{+16.09} & \AheadJev{}\ResultCI{+13.13}{+10.18}{+15.92}\\
 & \PaperModeL{} & Initial & \AheadJev{}\ResultCI{+16.23}{+13.18}{+19.40} & \AheadJev{}\ResultCI{+7.85}{+2.58}{+12.72} & \AheadJev{}\ResultCI{+12.31}{+10.41}{+14.17} & \AheadJev{}\ResultCI{+10.91}{+8.36}{+13.17}\\
 & \PaperModeP{} & \PaperModeL{}\textsuperscript{$\dagger$} & \AheadPoint{}\ResultCI{+6.01}{+3.22}{+8.84} & \AheadPoint{}\ResultCI{+3.01}{+0.65}{+6.02} & \ResultCI{+1.01}{\textminus{}0.27}{+2.37} & \AheadPoint{}\ResultCI{+2.23}{+0.90}{+3.74}\\
\bottomrule
\end{tabularx}
\caption{\textbf{Paired nDCG@10 differences, BM25 candidates.} LLM rows subtract the reference mode of Jev 1.13 from the listed model. $\dagger$ denotes a within-model comparison. Initial denotes the first-stage order. Intervals follow \Autoref{app:significance}.\PaperModeNote}
\label{tab:paired-primary-bm25}
\end{table*}
  \vspace{8pt}%
  \begin{table*}[htbp]
\centering
\PaperPairedTableFont
\setlength{\tabcolsep}{1.5pt}
\renewcommand{\arraystretch}{1.0}
\rowcolors{2}{TableStripe}{white}
\begin{tabularx}{\textwidth}{@{}>{\raggedright\arraybackslash}Xccllll@{}}
\toprule
\TableHeaderBlue
Model & Mode & \shortstack{Reference\\mode} & TREC DL & BEIR & BRIGHT & All\\
\midrule
GPT-5.6 Luna & \PaperModeP{} & \PaperModeP{} & \ResultCI{+0.51}{\textminus{}1.59}{+2.66} & \AheadJev{}\ResultCI{\textminus{}1.31}{\textminus{}2.70}{\textminus{}0.05} & \AheadJev{}\ResultCI{\textminus{}5.41}{\textminus{}7.22}{\textminus{}3.71} & \AheadJev{}\ResultCI{\textminus{}3.29}{\textminus{}4.77}{\textminus{}1.91}\\
 & \PaperModeP{} & \PaperModeL{} & \ResultCI{+2.38}{\textminus{}0.06}{+4.78} & \ResultCI{+0.96}{\textminus{}1.38}{+4.33} & \AheadJev{}\ResultCI{\textminus{}5.19}{\textminus{}7.44}{\textminus{}2.38} & \ResultCI{\textminus{}2.12}{\textminus{}4.23}{+0.18}\\
 & \PaperModeL{} & \PaperModeP{} & \ResultCI{+1.20}{\textminus{}1.50}{+4.00} & \ResultCI{\textminus{}3.62}{\textminus{}11.69}{+1.22} & \ResultCI{\textminus{}0.18}{\textminus{}2.08}{+1.35} & \ResultCI{\textminus{}1.41}{\textminus{}4.93}{+0.88}\\
 & \PaperModeL{} & \PaperModeL{} & \AheadLLM{}\ResultCI{+3.07}{+0.79}{+5.29} & \ResultCI{\textminus{}1.35}{\textminus{}6.74}{+2.23} & \ResultCI{+0.04}{\textminus{}1.58}{+1.63} & \ResultCI{\textminus{}0.24}{\textminus{}2.61}{+1.50}\\
 & \PaperModeL{} & \PaperModeP{}\textsuperscript{$\dagger$} & \ResultCI{+0.69}{\textminus{}1.73}{+3.25} & \ResultCI{\textminus{}2.31}{\textminus{}10.51}{+2.22} & \AheadList{}\ResultCI{+5.23}{+2.23}{+7.80} & \ResultCI{+1.88}{\textminus{}2.18}{+4.81}\\
\addlinespace[2pt]
GPT-5.6 Terra & \PaperModeP{} & \PaperModeP{} & \ResultCI{+1.14}{\textminus{}0.91}{+3.30} & \ResultCI{+0.86}{\textminus{}0.71}{+2.14} & \AheadJev{}\ResultCI{\textminus{}4.15}{\textminus{}6.65}{\textminus{}1.53} & \ResultCI{\textminus{}1.73}{\textminus{}3.59}{+0.01}\\
 & \PaperModeP{} & \PaperModeL{} & \AheadLLM{}\ResultCI{+3.01}{+1.02}{+5.03} & \AheadLLM{}\ResultCI{+3.13}{+1.15}{+6.00} & \AheadJev{}\ResultCI{\textminus{}3.93}{\textminus{}5.98}{\textminus{}1.96} & \ResultCI{\textminus{}0.56}{\textminus{}2.57}{+1.52}\\
 & \PaperModeL{} & \PaperModeP{} & \ResultCI{+1.89}{\textminus{}1.02}{+4.95} & \ResultCI{\textminus{}1.17}{\textminus{}7.17}{+2.57} & \ResultCI{+1.74}{\textminus{}0.20}{+3.25} & \ResultCI{+0.62}{\textminus{}2.10}{+2.48}\\
 & \PaperModeL{} & \PaperModeL{} & \AheadLLM{}\ResultCI{+3.77}{+0.97}{+6.44} & \ResultCI{+1.10}{\textminus{}2.28}{+3.58} & \AheadLLM{}\ResultCI{+1.97}{+0.50}{+3.35} & \AheadLLM{}\ResultCI{+1.78}{+0.21}{+3.06}\\
 & \PaperModeL{} & \PaperModeP{}\textsuperscript{$\dagger$} & \ResultCI{+0.76}{\textminus{}1.49}{+2.94} & \ResultCI{\textminus{}2.03}{\textminus{}7.78}{+1.30} & \AheadList{}\ResultCI{+5.90}{+2.97}{+8.85} & \ResultCI{+2.35}{\textminus{}0.89}{+5.07}\\
\addlinespace[2pt]
Gemini 3.5 Flash & \PaperModeP{} & \PaperModeP{} & \AheadLLM{}\ResultCI{+2.66}{+0.48}{+5.01} & \AheadLLM{}\ResultCI{+1.69}{+0.53}{+2.89} & \AheadJev{}\ResultCI{\textminus{}3.67}{\textminus{}5.51}{\textminus{}1.98} & \ResultCI{\textminus{}1.02}{\textminus{}2.61}{+0.48}\\
 & \PaperModeP{} & \PaperModeL{} & \AheadLLM{}\ResultCI{+4.53}{+2.47}{+6.54} & \AheadLLM{}\ResultCI{+3.96}{+1.56}{+7.47} & \AheadJev{}\ResultCI{\textminus{}3.45}{\textminus{}4.66}{\textminus{}2.28} & \ResultCI{+0.15}{\textminus{}1.80}{+2.36}\\
 & \PaperModeL{} & \PaperModeP{} & \ResultCI{+2.49}{\textminus{}0.21}{+5.35} & \ResultCI{+0.49}{\textminus{}2.35}{+2.43} & \ResultCI{\textminus{}1.30}{\textminus{}6.31}{+2.26} & \ResultCI{\textminus{}0.27}{\textminus{}3.13}{+1.85}\\
 & \PaperModeL{} & \PaperModeL{} & \AheadLLM{}\ResultCI{+4.36}{+2.00}{+6.64} & \AheadLLM{}\ResultCI{+2.76}{+1.06}{+4.43} & \ResultCI{\textminus{}1.08}{\textminus{}5.70}{+1.91} & \ResultCI{+0.90}{\textminus{}1.76}{+2.81}\\
 & \PaperModeL{} & \PaperModeP{}\textsuperscript{$\dagger$} & \ResultCI{\textminus{}0.18}{\textminus{}2.29}{+1.75} & \ResultCI{\textminus{}1.20}{\textminus{}4.56}{+1.12} & \ResultCI{+2.37}{\textminus{}1.48}{+5.15} & \ResultCI{+0.75}{\textminus{}1.63}{+2.77}\\
\addlinespace[2pt]
Gemini 3 Pro & \PaperModeP{} & \PaperModeP{} & \ResultCI{+1.26}{\textminus{}1.07}{+3.69} & \ResultCI{\textminus{}0.82}{\textminus{}2.59}{+1.00} & \AheadJev{}\ResultCI{\textminus{}4.36}{\textminus{}6.85}{\textminus{}1.82} & \AheadJev{}\ResultCI{\textminus{}2.48}{\textminus{}4.19}{\textminus{}0.82}\\
 & \PaperModeP{} & \PaperModeL{} & \AheadLLM{}\ResultCI{+3.13}{+1.11}{+5.14} & \ResultCI{+1.45}{\textminus{}1.28}{+5.85} & \AheadJev{}\ResultCI{\textminus{}4.13}{\textminus{}5.39}{\textminus{}2.76} & \ResultCI{\textminus{}1.31}{\textminus{}3.12}{+1.01}\\
 & \PaperModeL{} & \PaperModeP{} & \ResultCI{+1.79}{\textminus{}1.09}{+4.83} & \ResultCI{\textminus{}1.63}{\textminus{}6.49}{+1.35} & \ResultCI{+0.10}{\textminus{}1.97}{+1.63} & \ResultCI{\textminus{}0.43}{\textminus{}2.67}{+1.21}\\
 & \PaperModeL{} & \PaperModeL{} & \AheadLLM{}\ResultCI{+3.66}{+1.02}{+6.26} & \ResultCI{+0.64}{\textminus{}1.66}{+2.56} & \ResultCI{+0.33}{\textminus{}1.16}{+1.78} & \ResultCI{+0.74}{\textminus{}0.51}{+1.89}\\
 & \PaperModeL{} & \PaperModeP{}\textsuperscript{$\dagger$} & \ResultCI{+0.53}{\textminus{}2.19}{+3.26} & \ResultCI{\textminus{}0.82}{\textminus{}7.14}{+3.00} & \AheadList{}\ResultCI{+4.46}{+2.21}{+6.42} & \ResultCI{+2.05}{\textminus{}0.91}{+4.21}\\
\addlinespace[2pt]
Jev 1.13 & \PaperModeP{} & Initial & \ResultCI{+2.76}{\textminus{}1.16}{+6.62} & \AheadJev{}\ResultCI{+4.15}{+0.46}{+7.41} & \AheadJev{}\ResultCI{+15.30}{+10.62}{+19.50} & \AheadJev{}\ResultCI{+9.85}{+6.20}{+13.45}\\
 & \PaperModeL{} & Initial & \ResultCI{+0.89}{\textminus{}1.76}{+3.47} & \ResultCI{+1.88}{\textminus{}3.52}{+6.18} & \AheadJev{}\ResultCI{+15.07}{+11.84}{+17.82} & \AheadJev{}\ResultCI{+8.68}{+4.86}{+12.17}\\
 & \PaperModeP{} & \PaperModeL{}\textsuperscript{$\dagger$} & \ResultCI{+1.87}{\textminus{}0.85}{+4.44} & \ResultCI{+2.27}{\textminus{}0.07}{+5.47} & \ResultCI{+0.23}{\textminus{}1.70}{+2.32} & \ResultCI{+1.17}{\textminus{}0.32}{+2.90}\\
\bottomrule
\end{tabularx}
\caption{\textbf{Paired nDCG@10 differences, BGE candidates.} LLM rows subtract the reference mode of Jev 1.13 from the listed model. $\dagger$ denotes a within-model comparison. Initial denotes the first-stage order. Intervals follow \Autoref{app:significance}.\PaperModeNote}
\label{tab:paired-primary-bge}
\end{table*}
  \end{minipage}
  \end{table*}%

\begin{table*}[htbp]
\centering
\PaperPairedTableFont
\setlength{\tabcolsep}{1.5pt}
\renewcommand{\arraystretch}{1.0}
\rowcolors{2}{TableStripe}{white}
\begin{tabularx}{\textwidth}{@{}>{\raggedright\arraybackslash}Xccllll@{}}
\toprule
\TableHeaderBlue
Model & Mode & \shortstack{Jev 1.13\\mode} & TREC DL & BEIR & BRIGHT & All\\
\midrule
BGE-reranker-v2-m3 & \PaperModeP{} & \PaperModeP{} & \ResultCI{\textminus{}1.25}{\textminus{}4.75}{+2.14} & \ResultCI{+4.75}{\textminus{}0.84}{+10.63} & \AheadJev{}\ResultCI{+18.57}{+13.70}{+22.92} & \AheadJev{}\ResultCI{+11.44}{+6.84}{+15.88}\\
 & \PaperModeP{} & \PaperModeL{} & \AheadNeural{}\ResultCI{\textminus{}3.12}{\textminus{}5.90}{\textminus{}0.31} & \ResultCI{+2.48}{\textminus{}2.18}{+6.51} & \AheadJev{}\ResultCI{+18.34}{+14.89}{+21.43} & \AheadJev{}\ResultCI{+10.27}{+5.99}{+14.52}\\
\addlinespace[2pt]
Qwen3-Reranker-0.6B & \PaperModeP{} & \PaperModeP{} & \AheadJev{}\ResultCI{+4.46}{+0.80}{+8.26} & \ResultCI{\textminus{}0.80}{\textminus{}5.47}{+3.15} & \AheadJev{}\ResultCI{+13.17}{+7.38}{+18.92} & \AheadJev{}\ResultCI{+6.95}{+2.63}{+11.35}\\
 & \PaperModeP{} & \PaperModeL{} & \ResultCI{+2.59}{\textminus{}0.50}{+5.79} & \ResultCI{\textminus{}3.06}{\textminus{}9.54}{+2.39} & \AheadJev{}\ResultCI{+12.94}{+8.67}{+16.95} & \AheadJev{}\ResultCI{+5.78}{+1.12}{+10.18}\\
\addlinespace[2pt]
Qwen3-Reranker-4B & \PaperModeP{} & \PaperModeP{} & \ResultCI{\textminus{}1.93}{\textminus{}5.23}{+1.26} & \AheadNeural{}\ResultCI{\textminus{}5.95}{\textminus{}11.43}{\textminus{}1.28} & \AheadJev{}\ResultCI{+7.31}{+3.28}{+11.27} & \ResultCI{+1.32}{\textminus{}2.71}{+5.11}\\
 & \PaperModeP{} & \PaperModeL{} & \AheadNeural{}\ResultCI{\textminus{}3.80}{\textminus{}6.44}{\textminus{}1.28} & \AheadNeural{}\ResultCI{\textminus{}8.21}{\textminus{}15.62}{\textminus{}2.20} & \AheadJev{}\ResultCI{+7.08}{+4.37}{+9.60} & \ResultCI{+0.15}{\textminus{}4.34}{+4.12}\\
\addlinespace[2pt]
RankZephyr 7B & \PaperModeL{} & \PaperModeP{} & \ResultCI{\textminus{}2.32}{\textminus{}5.38}{+0.49} & \AheadJev{}\ResultCI{+3.38}{+1.13}{+5.75} & \AheadJev{}\ResultCI{+12.87}{+8.70}{+16.77} & \AheadJev{}\ResultCI{+7.83}{+4.68}{+11.07}\\
 & \PaperModeL{} & \PaperModeL{} & \AheadNeural{}\ResultCI{\textminus{}4.19}{\textminus{}6.77}{\textminus{}1.70} & \ResultCI{+1.11}{\textminus{}1.59}{+4.01} & \AheadJev{}\ResultCI{+12.64}{+8.97}{+16.21} & \AheadJev{}\ResultCI{+6.67}{+3.37}{+10.16}\\
\addlinespace[2pt]
Qwen3-8B & \PaperModeP{} & \PaperModeP{} & \ResultCI{+0.80}{\textminus{}1.62}{+3.19} & \AheadJev{}\ResultCI{+10.24}{+4.78}{+18.97} & \AheadJev{}\ResultCI{+7.54}{+5.97}{+9.06} & \AheadJev{}\ResultCI{+8.01}{+5.37}{+11.69}\\
 & \PaperModeP{} & \PaperModeL{} & \ResultCI{\textminus{}1.08}{\textminus{}3.57}{+1.53} & \AheadJev{}\ResultCI{+7.97}{+3.30}{+14.09} & \AheadJev{}\ResultCI{+7.31}{+4.84}{+9.25} & \AheadJev{}\ResultCI{+6.84}{+4.41}{+9.71}\\
 & \PaperModeL{} & \PaperModeP{} & \ResultCI{\textminus{}0.82}{\textminus{}3.59}{+1.79} & \AheadJev{}\ResultCI{+5.87}{+2.32}{+10.94} & \AheadJev{}\ResultCI{+7.73}{+4.89}{+10.92} & \AheadJev{}\ResultCI{+6.26}{+3.85}{+9.00}\\
 & \PaperModeL{} & \PaperModeL{} & \AheadNeural{}\ResultCI{\textminus{}2.69}{\textminus{}5.10}{\textminus{}0.36} & \AheadJev{}\ResultCI{+3.60}{+0.67}{+6.57} & \AheadJev{}\ResultCI{+7.50}{+5.57}{+9.31} & \AheadJev{}\ResultCI{+5.09}{+3.08}{+7.00}\\
\addlinespace[2pt]
Qwen3.5-27B & \PaperModeP{} & \PaperModeP{} & \ResultCI{+2.39}{\textminus{}0.62}{+5.31} & \AheadJev{}\ResultCI{+5.70}{+3.30}{+8.43} & \AheadJev{}\ResultCI{+3.36}{+1.80}{+5.47} & \AheadJev{}\ResultCI{+4.19}{+2.83}{+5.80}\\
 & \PaperModeP{} & \PaperModeL{} & \ResultCI{+0.52}{\textminus{}2.28}{+3.43} & \AheadJev{}\ResultCI{+3.43}{+1.98}{+5.06} & \AheadJev{}\ResultCI{+3.14}{+1.75}{+4.66} & \AheadJev{}\ResultCI{+3.03}{+2.00}{+4.10}\\
 & \PaperModeL{} & \PaperModeP{} & \ResultCI{\textminus{}1.11}{\textminus{}4.20}{+1.83} & \ResultCI{+3.06}{\textminus{}1.18}{+9.93} & \ResultCI{+0.79}{\textminus{}1.53}{+4.00} & \ResultCI{+1.51}{\textminus{}0.85}{+4.79}\\
 & \PaperModeL{} & \PaperModeL{} & \AheadNeural{}\ResultCI{\textminus{}2.99}{\textminus{}5.44}{\textminus{}0.48} & \ResultCI{+0.79}{\textminus{}2.20}{+5.05} & \ResultCI{+0.57}{\textminus{}0.73}{+2.10} & \ResultCI{+0.35}{\textminus{}1.15}{+2.24}\\
\bottomrule
\end{tabularx}
\caption{\textbf{Jev 1.13 versus neural and open-source rerankers, BGE candidates.} Entries subtract the listed model from Jev 1.13. Intervals follow \Autoref{app:significance}.\PaperModeNote}
\label{tab:paired-neural-open}
\end{table*}
\FloatBarrier

\subsection{Mechanism Analysis}
\label{app:mechanism-results}
\label{app:mechanism-audit}

The following results expand the three observations in \Autoref{sec:mechanism}. Annotation definitions, candidate selection, and aggregation are specified in \Autoref{app:mechanism-methods}.

\subsubsection{Recovery of Useful Support}
\label{app:mechanism-support-recovery}

\begin{papertable}{0.50\textwidth}
\centering
\fontsize{8.8}{10.5}\selectfont
\setlength{\tabcolsep}{3pt}
\renewcommand{\arraystretch}{1.12}
\rowcolors{2}{TableStripe}{white}
\begin{tabular}{@{}lrrr@{}}
\toprule
\TableHeaderBlue
Model & D recall & S recall & S/query\\
\midrule
\JevRow
Jev 1.13 & 97.37\% & 73.33\% & 0.811\\
GPT-5.6 Terra & 96.26\% & 64.44\% & 0.697\\
Gemini 3.5 Flash & 94.31\% & 64.85\% & 0.703\\
\bottomrule
\end{tabular}
\caption{\textbf{Support recovered in the top-10.} Recall is conditional on the common top-100 pool. D denotes sufficient answers and S denotes partial support. D covers 218 queries in 11 nonempty domains, and S covers 653 queries in 12 domains. S count/query includes all 1,374 queries. Means weight represented domains equally.}
\label{tab:mechanism-support-recovery}
\end{papertable}

All three pointwise models retain most candidate documents that provide a sufficient answer. Their separation is clearer for partial support, where Jev's recall is about nine percentage points higher than either LLM's (\Autoref{tab:mechanism-support-recovery}). The distinction matters on BRIGHT because a useful principle or intermediate step can contribute to solving the query even when the document leaves part of the problem open.

Among official-positive query--document pairs in Jev's top-10 results and absent from both LLMs' top-10 results, 139 are annotated as useful. Of these, 134 provide partial support and five provide sufficient answers. This composition shows that Jev's additional useful results mainly supply intermediate information. The count refers to query--document pairs, allowing the same document to contribute to different queries.
\PaperClearTableWrap
\PaperClearWrap

\subsubsection{Pointwise Score Granularity}
\label{app:mechanism-score-ties}

\begin{papertable}{0.50\textwidth}
\centering
\fontsize{8.8}{10.5}\selectfont
\setlength{\tabcolsep}{3pt}
\renewcommand{\arraystretch}{1.12}
\rowcolors{2}{TableStripe}{white}
\begin{tabular}{@{}lrrr@{}}
\toprule
\TableHeaderBlue
Model & Distinct & Tied pairs & Cutoff ties\\
\midrule
\JevRow
Jev 1.13 & --- & --- & ---\\
GPT-5.6 Terra & 17.80 & 19.25\% & 63.31\%\\
Gemini 3.5 Flash & 8.71 & 37.64\% & 84.34\%\\
\bottomrule
\end{tabular}
\caption{\textbf{Native pointwise score ties.} Same 1,374 queries, 100 candidates each; 12-domain macro means. Cutoff ties span ranks 10 and 11. Jev 1.13 scores were not retained; no scores are inferred from ranks.}
\label{tab:mechanism-score-ties}
\end{papertable}

The LLMs use relatively few distinct relevance scores within each 100-document candidate pool (\Autoref{tab:mechanism-score-ties}). Many candidates therefore remain equally ranked by the score itself. Ties span the top-10 boundary in about 63\% of GPT-5.6 Terra queries and 84\% of Gemini 3.5 Flash queries. For these queries, the tie-breaking rule determines which equally scored candidates occupy the final retrieved positions.

Rounding the stored probabilities to three decimal places leaves the scores unchanged. Rounding to two decimal places also leaves both models' cutoff-tie rates unchanged. The boundary ambiguity is therefore already present in the recorded scores. Native Jev scores would be needed to extend this comparison to its score granularity.
\PaperClearTableWrap
\PaperClearWrap

\subsubsection{Partial Support Across Formulations}
\label{app:mechanism-formulations}

% Common complete cohort; all quantities derived from frozen existing labels.
\begin{papertable}{0.50\textwidth}
\centering
\fontsize{8.8}{10.5}\selectfont
\setlength{\tabcolsep}{3pt}
\renewcommand{\arraystretch}{1.15}
\rowcolors{2}{TableStripe}{white}
\begin{tabular}{@{}lrrc@{}}
\toprule
\TableHeaderBlue
Model & \shortstack{Pointwise\\(\%)} & \shortstack{Listwise\\(\%)} & \shortstack{$\Delta$ pp\\{[95\% CI]}}\\
\midrule
\JevRow
Jev 1.13 & 72.6 & 77.1 & \ResultStack{+4.5}{\textminus{}4.1}{13.4}\\
\addlinespace[2.5pt]
GPT-5.6 Terra & 47.1 & 87.6 & \ResultStack{+40.5}{31.3}{49.7}\\
\addlinespace[2.5pt]
Gemini 3.5 Flash & 48.9 & 80.0 & \ResultStack{+31.1}{20.8}{41.4}\\
\addlinespace[2.5pt]
Qwen3-Reranker-4B & 57.5 & --- & ---\\
\bottomrule
\end{tabular}
\caption{\textbf{Partial-support preference agreement.} Evaluated on 191 selected pairs with both documents fully visible. Means weight all 12 domains equally. Change intervals use 10,000 paired query resamples within domain. Qwen3-Reranker-4B is a pointwise reference.}
\label{tab:mechanism-formulations}
\end{papertable}

On the 191 selected pairs, listwise ranking raises the LLMs' agreement with the preference for partial support substantially (\Autoref{tab:mechanism-formulations}). Jev already orders more of these pairs correctly pointwise and gains less from changing formulation. Its listwise output corrects 29 pointwise errors while introducing 25 new errors. After domain weighting, the corrections contribute 16.1 percentage points and the new errors offset 11.6 points. This balance explains the smaller net change in Jev's preference agreement.

The same pattern appears in the wider 232-pair cohort before the full-visibility filter and when independently repeated annotations replace their original labels. These comparisons describe transitions among the selected pointwise disagreements. They connect the larger LLM listwise gains to improved prioritization of useful partial support within that cohort.
\PaperClearTableWrap
\PaperClearWrap

\subsubsection{Running Example}
\label{app:mechanism-provenance}

BRIGHT Biology query 52 asks whether two eyes are necessary for 3D vision. Its relevant passage, \path{3D_vision/Binocular_disparity_2.txt}, explains how visual neurons respond to differences between the images received by the eyes. This supplies a concrete component of an explanation of depth perception, while leaving the query's questions about monocular vision and adaptation open. The annotation therefore assigns partial support.

The passage ranks 47th under BGE, 7th under pointwise Jev, 20th under GPT-5.6 Terra, and 30th under Gemini 3.5 Flash. The LLM tie groups occupy ranks 19--20 and 17--38, respectively. Only Jev includes it in the pointwise top-10 results. This example was selected after inspecting the rankings. Both paired documents are useful, so it falls outside the 191-pair cohort.
\PaperClearWrap

\end{document}